\documentclass[journal,10pt]{IEEEtran}
\usepackage{amsmath,amssymb}
\usepackage{cite}
\usepackage{graphicx}
\usepackage[caption=false,font=footnotesize]{subfig}
\usepackage{booktabs}

\newcommand{\bfx}{\mathbf{x}}
\newcommand{\bff}{\mathbf{f}}
\newcommand{\bfg}{\mathbf{g}}
\newcommand{\bfh}{\mathbf{h}}
\newcommand{\bfu}{\mathbf{u}}
\newcommand{\bfe}{\mathbf{e}}
\newcommand{\bfy}{\mathbf{y}}
\newcommand{\bea}{\begin{eqnarray}}
\newcommand{\eea}{\end{eqnarray}}

\newtheorem{assumption}{Assumption}
\newtheorem{lemma}{Lemma}
\newtheorem{theorem}{Theorem}
\newtheorem{proposition}{Proposition}

\newtheorem{remark}{Remark}

\title{Data-Driven Optimisation-Based Point-to-Point
Iterative Learning Control with Faster Convergence}

\author{Zeyu~Li, Yangmengfei~Xu, Ying~Tan, and~Denny~Oetomo%
\thanks{This work has been submitted to the IEEE for
possible publication. Copyright may be transferred
without notice, after which this version may no
longer be accessible.}%
\thanks{Zeyu Li was with the Department of Mechanical
Engineering, The University of Melbourne, Parkville,
VIC 3010, Australia.}%
\thanks{Yangmengfei Xu, Ying Tan, and Denny Oetomo are
with the Department of Mechanical Engineering,
The University of Melbourne, Parkville, VIC 3010,
Australia (e-mail: yangmengfei@unimelb.edu.au;
yingt@unimelb.edu.au; doetomo@unimelb.edu.au).
\textit{(Corresponding author: Yangmengfei Xu.)}}%
}

\begin{document}
\maketitle

\begin{abstract}

In repetitive tasks such as spot welding, a robot must position its end-effector accurately at a few target instants while keeping the tracking error within a prescribed envelope throughout the motion.
These requirements motivate point-to-point iterative learning control (ILC), often formulated as an optimisation problem in which the feedforward input is learned to minimise the target errors subject to output constraints.
Computing the cost gradient requires a plant model; without one, it is estimated from trial data, which needs many trials when the feedforward input is learned at every sampling instant.
Since accuracy matters only at the target instants, we use trial-to-trial dithers to learn target-specific feedforward inputs, reducing the problem dimension and accelerating convergence.
Barrier Lyapunov function feedback at every sampling instant enforces the output constraint.
We show that, under appropriate assumptions, the tracking error remains within the envelope, including between sampling instants, and the target errors converge to a tunable neighbourhood of zero.
In simulations, at comparable accuracy, the proposed method required 71\% fewer trials than a dither-based full-grid ILC baseline to reach and stay within the target-error tolerance.
On a commercial rehabilitation robot with six learned feedforward values, all three target errors stayed below 7~mm from trial~114 onward, and the measured tracking error remained within the 20~mm envelope.

\end{abstract}


\section{Introduction}
\label{sec:introduction}

\IEEEPARstart{T}{racking} a given reference trajectory is a common objective in robotic motion control~\cite{LynchPark2017}. The reference trajectory specifies the desired end-effector position as a function of time, and the tracking error is the difference between the actual and desired positions. However, some tasks require high tracking accuracy only at specific instants. In repetitive robotic spot welding, for example, the reference trajectory passes through each weld location at the scheduled instant of contact. The welding gun must track the reference accurately at these target instants. Between welds, it may deviate from the reference trajectory within a prescribed tracking-error envelope. Because the same motion is repeated, the errors measured at the target instants in one trial can be used to improve positioning accuracy in subsequent trials. This motivates point-to-point iterative learning control (ILC), which aims to
improve tracking accuracy at the target instants over successive
trials~\cite{BristowEtAl2006,FreemanEtAl2011}.

Point-to-point (P2P) ILC is a special case of ILC, an approach developed to improve robot
tracking on repetitive tasks using data from earlier
trials~\cite{ArimotoEtAl1984}. A typical ILC law uses the control input
and tracking error from the previous trial to update the feedforward
input for the next trial~\cite{BristowEtAl2006}. The learned feedforward
input can be combined with feedback based on the tracking error measured
during the current trial~\cite{AhnEtAl2007}. Over the past four decades,
ILC research has produced a wide range of learning algorithms and methods
for analysing their convergence. For an overview, see the
surveys~\cite{BristowEtAl2006,AhnEtAl2007,WangEtAl2009} and the references
therein.

In P2P ILC, the learning objective is to improve tracking accuracy at
prescribed target instants~\cite{FreemanEtAl2011}. As the spot-welding
example illustrates, the motion between targets can also be subject to
constraints. The problem studied here is therefore to learn a feedforward
input that reduces the tracking errors at the targets while keeping the
tracking error within a prescribed envelope throughout each trial. An optimisation formulation expresses these two requirements directly.
The cost penalises tracking errors at the target
instants~\cite{FreemanEtAl2011}. One choice is a quadratic cost, as used
in norm-optimal ILC~\cite{AmannEtAl1996}. The prescribed tracking-error
envelope defines an output constraint that can be imposed directly in
the optimisation problem~\cite{FreemanTan2013,MishraEtAl2011}. To solve such an optimisation problem, the learning law typically uses
the cost gradient to update the feedforward input~\cite{OwensHatonen2005}.
The cost can be evaluated from the target errors measured after each
trial. Computing its gradient analytically, however, typically requires
a plant model, which is usually called a nominal
model~\cite{FreemanEtAl2011,DinhEtAl2012}. This model describes how the
target outputs respond to changes in the feedforward input. For example,
Dinh et al.~\cite{DinhEtAl2012} designed a P2P ILC update using a nominal
plant model and analysed its convergence in the presence of model
uncertainty.

When a nominal plant model is unavailable, the feedforward update must
be determined from trial data. Existing approaches construct a model or
a data-based representation from previous
trials~\cite{JanssensEtAl2013,JiangEtAl2023}, estimate the cost gradient
through dedicated experiments~\cite{AarnoudseOomen2021,AarnoudseOomen2025,HuoEtAl2020},
or estimate the input--output relation online across
trials~\cite{ChiEtAl2017,BuEtAl2025}.  In our earlier ILC method~\cite{LiEtAl2022}, we applied small prescribed
perturbations, called dithers, to the feedforward input across successive
tracking trials. The resulting cost measurements provide gradient
information without requiring a plant model or additional experiments.
However, learning an $m$-dimensional feedforward input at each of $N$
sampling instants creates an optimisation problem with $mN$ decision
variables. For example, a two-axis robot performing a 10-s motion at
500~Hz would have 10{,}000 feedforward values to learn. The dither-based
update must distinguish the effects of perturbations to all $mN$
decision variables from a single cost measurement per trial. As the
number of decision variables grows, more trials can be needed to
estimate the gradient, slowing convergence of the feedforward learning.

Since high tracking accuracy is required only at the target instants,
we use trial-to-trial dithers to learn target-specific feedforward
inputs. Each learned input is applied over a short interval preceding
its associated target. With $m$ input channels and $M$ targets, this
parameterisation reduces the number of decision variables from $mN$
to $mM$, independently of the feedback sampling rate. The prescribed
intervals play the role of basis functions, and the learned input
values are their weights~\cite{VanDeWijdevenBosgra2010,DellaSantinaAngelini2021}.

While the learned feedforward inputs improve accuracy at the targets,
we use a barrier Lyapunov function (BLF) to design feedback that is
applied at every sampling instant. The BLF grows without bound as the
tracking error approaches its prescribed limit, so bounding the BLF
keeps the error within the envelope~\cite{TeeEtAl2009}. BLFs have been
used in ILC for uncertain nonlinear systems~\cite{JinXu2013} and in
feedback-based ILC for robotic manipulators with feedforward learning
over the full motion~\cite{SebastianEtAl2018,SebastianEtAl2019}. In the
proposed design, feedback enforces the envelope throughout the motion,
and the errors measured at the targets after each trial define the
cost used to update the target-specific feedforward inputs.

The analysis must address two questions. First, how does the learning
update account for the fact that a feedforward input applied before
one target can affect the errors at later targets? Second, how does
feedback applied at sampling instants maintain the envelope between
samples, where the tracking error can exceed its sampled
values~\cite{OomenEtAl2009}?

The contributions are as follows.
\begin{enumerate}
\item We develop an output-constrained P2P ILC method for a class of
nonlinear sampled-data systems. Trial-to-trial dithers update one
feedforward parameter per input channel and target using the measured
target errors. For a fixed task, the number of learned parameters is
independent of the feedback sampling rate.

\item We establish that, under appropriate assumptions and with a
sufficiently short sampling period, the tracking error remains within
the prescribed envelope throughout each trial, including between
sampling instants. We analyse the exact-gradient update while
accounting for the coupling between targets, then relate the
dither-based update to it by averaging over a dither period. The
target errors converge to a tunable neighbourhood of zero over
successive trials.
\end{enumerate}

Simulations support the theoretical results. At comparable
tracking accuracy, the proposed method required 71\% fewer trials than
a dither-based full-grid ILC baseline to reach and stay within the target-error
tolerance. In experiments on a two-axis ArmMotus M2 rehabilitation robot
with 500~Hz feedback, all three target errors stayed below 7~mm from
trial~114 onward with six learned feedforward values, while the measured
tracking error remained within the prescribed 20~mm envelope.

This paper is organised as follows. The next section introduces the
notation and formulates the problem. The subsequent sections present
the controller design and its analysis, followed by the simulation
and experimental results.

\section{Preliminaries and Problem Formulation}
\label{sec:problem}

This section introduces the notation and describes the nonlinear
sampled-data plant and the assumptions used in the analysis. We then
formulate the output-constrained P2P ILC problem. The learning objective
is to reduce the tracking errors at prescribed target instants over
successive trials, while the tracking error must remain within a
prescribed envelope throughout each trial, including between sampling
instants.

\subsection{Notation}
In this paper, $\mathbb{N}$ denotes the set of nonnegative integers,
$\mathbb{R}$ denotes the set of real numbers, and $\mathbb{R}^n$
denotes the $n$-dimensional Euclidean space. For a vector, $|\cdot|$ is the Euclidean norm; for a matrix, it is the induced norm. $I$ is the identity matrix of appropriate dimension. A continuous function $\alpha:\mathbb{R}_{\ge 0}\to\mathbb{R}_{\ge 0}$ is of class $\mathcal{K}$ if it is zero at zero and strictly increasing. A continuous function $\beta:\mathbb{R}_{\ge 0}\times\mathbb{R}_{\ge 0}\to\mathbb{R}_{\ge 0}$ is of class $\mathcal{KL}$ if $\beta(\cdot,s)$ is of class $\mathcal{K}$ for each fixed $s$ and $\beta(r,\cdot)$ decreases to zero for each fixed $r$ \cite{Khalil2002}. We write $g(\varepsilon)=\mathcal{O}(\varepsilon)$ if $|g(\varepsilon)|\le c\varepsilon$ for some $c>0$ and all sufficiently small $\varepsilon>0$ \cite{Khalil2002}. The subscript $i\in\mathbb{N}$ indexes the trial (or iteration),
$t\in[0,T_f]$ denotes continuous time within a trial, and $k$ denotes
the sampling index.

\subsection{Problem Setting}

\noindent\underline{Plant Dynamics.}
The nonlinear plant performs the same task over the interval $[0,T_f]$
in each trial. Its continuous-time dynamics in trial $i$ are given by
\begin{equation}\label{eq:plant}
\dot{\bfx}_i(t)=\bff(\bfx_i(t))+\bfg(\bfx_i(t))\bfu_i(t),\qquad
\bfy_i(t)=\bfh(\bfx_i(t)),
\end{equation}
where $\bfx_i(t)\in\mathbb{R}^n$ is the unmeasured state,
$\bfu_i(t)\in\mathbb{R}^m$ is the control input, and
$\bfy_i(t)\in\mathbb{R}^m$ is the measured output. The maps
$\bff:\mathbb{R}^n\to\mathbb{R}^n$ and
$\bfg:\mathbb{R}^n\to\mathbb{R}^{n\times m}$ are unknown.
However, they satisfy the following assumption:
\begin{assumption}\label{ass:lipschitz}
The maps $\bff$, $\bfg$ and $\bfh$ are continuously differentiable and locally Lipschitz: for every compact set $\mathcal{D}\subset\mathbb{R}^n$ there exist constants $L_f$, $L_g$ and $L_h$ such that $|\bff(\bfx_1)-\bff(\bfx_2)|\le L_f|\bfx_1-\bfx_2|$, $|\bfg(\bfx_1)-\bfg(\bfx_2)|\le L_g|\bfx_1-\bfx_2|$ and $|\bfh(\bfx_1)-\bfh(\bfx_2)|\le L_h|\bfx_1-\bfx_2|$ for all $\bfx_1,\bfx_2\in\mathcal{D}$.
\end{assumption}
Under Assumption~\ref{ass:lipschitz}, for each initial condition and
piecewise-constant control input, system~\eqref{eq:plant} admits a
unique local state trajectory \cite{Khalil2002}. For a discussion of relative degree in ILC,
including extensions to systems with higher relative degree,
see~\cite{XuTan2003}.

\begin{assumption}\label{ass:rd1}
System~\eqref{eq:plant} has relative degree one. The matrix
$\frac{\partial\bfh}{\partial\bfx}(\bfx)\bfg(\bfx)$ is nonsingular
for all $\bfx\in\mathbb{R}^n$, and there exists a constant $C_0>0$
such that
\[
\left|\frac{\partial\bfh}{\partial\bfx}(\bfx)\bfg(\bfx)\right|
\geq C_0
\qquad \text{for all } \bfx\in\mathbb{R}^n.
\]
\end{assumption}

Only the output $\bfy_i$ is measured, and the plant maps $\bff$ and
$\bfg$ are unknown. The following assumption ensures that boundedness
of the output implies boundedness of the state over each trial.

\begin{assumption}\label{ass:bobs}
System~\eqref{eq:plant} is bounded-output bounded-state on $[0,T_f]$: there exist a class-$\mathcal{K}$ function $\alpha_y$ and a constant $c_y\ge 0$ such that $|\bfx_i(t)|\le\alpha_y\big(\sup_{\tau\in[0,t]}|\bfy_i(\tau)|\big)+c_y$ for all $t\in[0,T_f]$.
\end{assumption}

This paper focuses on the tracking problem of designing a controller
for a given reference trajectory $\bfy_r$. For exact tracking to be
possible, the plant must be able to generate $\bfy_r$ over the trial
interval $[0,T_f]$. The following assumption states that there is a
unique state trajectory $\bfx_r$ and associated input $\bfu_r$ that
generate this reference output.

\begin{assumption}\label{ass:reference}
The reference $\bfy_r$ is realisable, i.e., there exists a unique pair $(\bfx_r,\bfu_r)$ satisfying~\eqref{eq:plant} with $\bfy_r=\bfh(\bfx_r)$.
\end{assumption}
The following assumption is standard in ILC, as discussed
in~\cite{XuTan2003}.
\begin{assumption}\label{ass:reset}
Every trial starts from the reference initial state, $\bfx_i(0)=\bfx_r(0)$ for all $i\in\mathbb{N}$.
\end{assumption}

\noindent\underline{Digital Implementation.} Given the widespread use of digital control in practice, we consider
a digital controller with sampling period $\delta t$. Let $N=T_f/\delta t$ be an integer, so that each trial
contains $N$ sampling intervals. Define
$\bfx_i[k]=\bfx_i(k\delta t)$ and
$\bfy_i[k]=\bfy_i(k\delta t)$ for $k=0,1,\ldots,N$.
A zero-order hold applies $\bfu_i(t)=\bfu_i[k]$ for
$t\in[k\delta t,(k+1)\delta t)$ and $k=0,1,\ldots,N-1$.

We consider plants whose exact zero-order-hold model has the
input-affine form
\bea \label{eq:plant_d}
\bfx_i[k+1]=\bff_d(\bfx_i[k])+\bfg_d(\bfx_i[k])\bfu_i[k],
\ \bfy_i[k]=\bfh(\bfx_i[k]).
\eea
The maps $\bff_d$ and $\bfg_d$ are dependent on the sampling
period $\delta t$ and are also unknown.

Given a reference output $\bfy_r(t)$, the tracking error at the $i^{th}$ iteration is defined as
\bea
\bfe_i(t)=\bfy_r(t)-\bfy_i(t), \hspace{0.2in} \bfe_i[k]=\bfe_i(k\delta t). \label{eqn_tracking_error}
\eea

\noindent\underline{Point-to-Point Tracking Problem.} As discussed in the Introduction, the focus of this work is point-to-point (P2P) tracking. More precisely, the task specifies $M$ target instants $0<t^0<t^1<\cdots<t^{M-1}\le T_f$, which are fixed in advance rather than optimised as in~\cite{ChenEtAl2018}. The sampling period is chosen such that each target instant is a sampling instant, $t^l=k^l\delta t$ with integers $k^l\ge 1$. The errors at the targets are collected in
\begin{equation}
\bar{\bfe}_i=\big[\bfe_i[k^0]^\top,\ \bfe_i[k^1]^\top,\ \ldots,\ \bfe_i[k^{M-1}]^\top\big]^\top\in\mathbb{R}^{mM}.\label{eqn_stacked_targeted_error}
\end{equation}
We define the cost as a function of the stacked target-error vector
$\bar{\bfe}\in\mathbb{R}^{mM}$:
\begin{equation}\label{eq:cost}
J(\bar{\bfe})=\frac{\kappa}{2}|\bar{\bfe}|^2,
\qquad \kappa>0,
\end{equation}
where $\bar{\bfe}$ is defined as (\ref{eqn_stacked_targeted_error}). We denote the cost for trial $i$ by $J_i=J(\bar{\bfe}_i)$. After the
trial, we compute $J_i$ from the tracking errors measured at the
target instants.

\textit{Control objectives:} For a given envelope $\Delta>0$ and target tolerance $\nu>0$, choose the sampling period $\delta t$ and a control law such that
\begin{enumerate}
\item[(O1)] $|\bfe_i(t)|<\Delta$ for all $t\in[0,T_f]$ and all $i\in\mathbb{N}$;
\item[(O2)] $\limsup_{i\to\infty}|\bfe_i[k^l]|\le\nu$ for $l=0,1,\ldots,M-1$.
\end{enumerate}
Objective (O1) must hold in every trial, including the early trials before learning has converged.  Objective~(O2) applies to each target individually.

Conventional model-based P2P ILC uses a known nominal plant model to
determine how changes in the feedforward input affect tracking at the
target instants~\cite{FreemanEtAl2011,DinhEtAl2012}. In the notation
of~\eqref{eq:plant}, such a model is specified by the maps $\bff$,
$\bfg$, and $\bfh$. Here, we seek to achieve both objectives without
relying on a nominal plant model. To address~(O2), we use the scalar cost $J_i$ computed from the
measured target errors after each trial to update the feedforward
input. To enforce~(O1), we design sampled output feedback to keep
the tracking error within the prescribed envelope throughout each
trial, including between sampling instants.

\section{Revisiting Iteration-Domain Dither-Based Gradient Estimation}
\label{sec:dither}

The feedforward update requires information about how the cost changes
with the parameters, although each trial provides only one scalar cost
measurement. We use discrete-time averaging to show how an
iteration-domain dither update inspired by Lie-bracket extremum
seeking approximates a gradient step. The period of the dither family
motivates the target-specific parameterisation in the next section.

\subsection{Dither-Based Update}
Let $J:\mathbb{R}^p\to\mathbb{R}$ be a smooth cost function of the
feedforward parameters $\bar{\bfu}$. Its value is measured after each
trial, and its gradient is unknown. We seek to approximate the ideal
gradient iteration
\begin{equation}\label{eq:gd}
\bar{\bfu}_{i+1}=\bar{\bfu}_i-\varepsilon\nabla J(\bar{\bfu}_i),
\end{equation}
where $\varepsilon>0$ is the learning step. Following~\cite{LiEtAl2022},
we apply $\bar{\bfu}^a_i$ in trial $i$ and use the measured cost to update
the parameters as
\bea\label{eq:dither}
\bar{\bfu}^a_{i+1}
={}\bar{\bfu}^a_i+(\varepsilon\Gamma)^{1/2}
\Big[\cos\!\big(J(\bar{\bfu}^a_i)\big)\,\mathbf{q}_i
+\sin\!\big(J(\bar{\bfu}^a_i)\big)\,\mathbf{d}_i\Big],
\eea
where $\Gamma$ is diagonal and positive definite. The measured cost
modulates the prescribed dither vectors $\mathbf{q}_i$ and $\mathbf{d}_i$
through bounded sine and cosine functions, as in
extremum seeking~\cite{TanEtAl2010,ScheinkerKrstic2014}.

\begin{assumption}\label{ass:dither}
For each $l=1,\ldots,p$, the entries $q_{i,l}$ and $d_{i,l}$ are bounded
and have a common period $K_l$ and zero mean. Let
$K=\operatorname{lcm}(K_1,\ldots,K_p)$ and define
\[
S_{ab}:=\sum_{i=0}^{K-1}\mathbf{a}_i
\left(\sum_{s=0}^{i}\mathbf{b}_s\right)^\top,
\qquad \mathbf{a},\mathbf{b}\in\{\mathbf{q},\mathbf{d}\}.
\]
For positive diagonal matrices $C_1$ and $C_2$,
\[
S_{qq}=S_{dd}=C_1,\qquad S_{qd}=-S_{dq}=C_2.
\]
\end{assumption}

\subsection{Discrete-Time Averaging}
Write~\eqref{eq:dither} as
$\bar{\bfu}^a_{i+1}=\bar{\bfu}^a_i+
\sqrt{\varepsilon}\,F_i(\bar{\bfu}^a_i)$, with
\[
F_i(\bar{\bfu})=\Gamma^{1/2}
\big[\cos(J(\bar{\bfu}))\,\mathbf{q}_i+
\sin(J(\bar{\bfu}))\,\mathbf{d}_i\big].
\]
The zero-mean dithers cancel the order-$\sqrt{\varepsilon}$ increment
over one period. Earlier updates change the cost measured in later
trials, producing an order-$\varepsilon$ drift. Expanding the $K$
updates from $\bar{\bfu}^a_0=\bar{\bfu}$ and applying
Assumption~\ref{ass:dither} gives
\begin{equation}\label{eq:dither_period_expansion}
\begin{aligned}
\bar{\bfu}^a_K-\bar{\bfu}
&=\varepsilon\sum_{j=0}^{K-1}DF_j(\bar{\bfu})
    \sum_{s=0}^{j-1}F_s(\bar{\bfu})
  +\mathcal{O}(\varepsilon^{3/2})\\
&=-\varepsilon\Gamma C_2\nabla J(\bar{\bfu})
  +\mathcal{O}(\varepsilon^{3/2}),
\end{aligned}
\end{equation}
uniformly on compact sets for fixed $K$. The drift arises from the
interaction of the two dither sequences, as in Lie-bracket extremum
seeking. Setting $\Gamma=KC_2^{-1}$ gives the ideal gradient
step~\eqref{eq:gd} as the leading-order increment per trial.

\begin{lemma}[Adapted from~\cite{LiEtAl2022}]\label{lem:closeness}
Let Assumption~\ref{ass:dither} hold and set $\Gamma=KC_2^{-1}$.
Fix $H>0$ and suppose the ideal iterates remain in a common compact
set for $\varepsilon i\leq H$ and all sufficiently small
$\varepsilon>0$. If $\bar{\bfu}^a_0=\bar{\bfu}_0$, then
\[
|\bar{\bfu}^a_i-\bar{\bfu}_i|=\mathcal{O}(\sqrt{\varepsilon})
\]
uniformly for $0\leq i\leq\lfloor H/(\varepsilon K)\rfloor K$.
\end{lemma}

Discrete-time averaging yields this bound by accumulating the
$\mathcal{O}(\varepsilon^{3/2})$ one-period discrepancy over a fixed
horizon in the scaled time $\varepsilon i$~\cite{BaiEtAl1988}.
The within-period variation is also $\mathcal{O}(\sqrt{\varepsilon})$.

\begin{remark}[Dimension of the learning problem]\label{rem:dimension}
Let $K_l=4K'_l=2^{l+1}$ and $r_{i,l}=\operatorname{mod}(i,K_l)$. The
following family satisfies Assumption~\ref{ass:dither}:
\begin{equation}\label{eq:dither_family}
(d_{i,l},q_{i,l})=
\begin{cases}
 (1,0),  & 0\leq r_{i,l}<K'_l,\\
 (0,1),  & K'_l\leq r_{i,l}<2K'_l,\\
 (-1,0), & 2K'_l\leq r_{i,l}<3K'_l,\\
 (0,-1), & 3K'_l\leq r_{i,l}<4K'_l.
\end{cases}
\end{equation}
The $l$th diagonal entries of $C_1$ and $C_2$ are $K/4$ and
$KK_l/16$, respectively~\cite{LiEtAl2022}, giving
$\Gamma_{ll}=16/K_l$. For this family, the common period
$K=2^{p+1}$ grows exponentially with $p$. A longer period may
require a smaller learning step to keep parameter variation small
over one period. This motivates learning feedforward parameters
associated with the targets.
\end{remark}
\section{Main Results}
\label{sec:design}

\begin{figure}[htb!]
\centering
\includegraphics{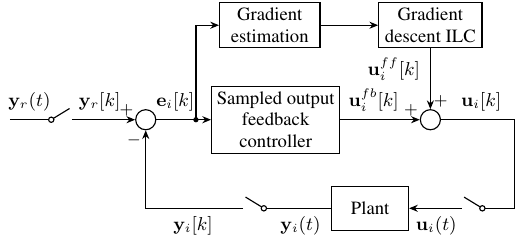}
\caption{Control structure. Feedback acts at every sampling instant to keep the tracking error inside the envelope, while the feedforward corrections at the target instants are learned from the measured target errors after each trial.}
\label{fig:diagram}
\end{figure}

To meet the control objective stated in the problem formulation,
we propose the controller shown in Fig.~\ref{fig:diagram}. The
feedforward term is learned across trials to improve tracking accuracy
at the prescribed target instants, while the feedback term is designed
to enforce the output constraint by keeping the tracking error within
the prescribed envelope throughout each trial, including between
sampling instants.

In trial $i$, the control input applied over
$[k\delta t,(k+1)\delta t)$ is
\begin{equation}\label{eq:input}
\bfu_i[k]=\bfu^{fb}_i[k]+\bfu^{ff}_i[k],
\qquad k=0,1,\ldots,N-1,
\end{equation}
where $\bfu^{fb}_i[k]$ is obtained by evaluating the continuous-time
feedback law at $t=k\delta t$, and $\bfu^{ff}_i[k]$ is the
feedforward correction learned from previous trials.

For each target instant $k^l$, the feedforward correction
$\bar{\bfu}_{i,l}\in\mathbb{R}^m$ is held constant over the $n_h\geq 1$
sampling periods immediately preceding the target. The hold intervals
are chosen to lie within the trial and to be disjoint. The feedforward
input is
\begin{equation}\label{eq:ff}
\bfu^{ff}_i[k]=
\begin{cases}
\bar{\bfu}_{i,l}, & k^l-n_h\leq k<k^l,\quad l=0,\ldots,M-1,\\
\mathbf{0}, & \text{otherwise}.
\end{cases}
\end{equation}
The vector
$\bar{\bfu}_i=[\bar{\bfu}_{i,0}^\top,\ldots,
\bar{\bfu}_{i,M-1}^\top]^\top\in\mathbb{R}^{mM}$
collects the learned corrections.

Because the sampled plant~\eqref{eq:plant_d} has relative degree one,
the input at $k^l-1$ affects the output at $k^l$. With $n_h=1$, the
correction is applied only over this final sampling interval. A longer
hold of duration $T_h=n_h\delta t$ gives the plant more time to respond
to the correction and avoids applying it as a short pulse when
$\delta t$ is small (Sections~\ref{sec:simulation}
and~\ref{sec:experiment}). The parameterisation uses one learned value
per input channel and target, so $p=mM$ is independent of both the
hold length $n_h$ and the sampling period $\delta t$.

\subsection{Barrier Lyapunov Function Feedback}
Let $\iota(\bfe)=\bfe^\top\bfe/\Delta^2$ measure how close the error is to the envelope, and let $V_b:[0,1)\to\mathbb{R}_{\ge 0}$ be continuously differentiable and increasing, with $V_b(\iota)\to\infty$ and $V_b'(\iota)\to\infty$ as $\iota\to 1$, where $V_b'=\mathrm{d}V_b/\mathrm{d}\iota$. A typical choice is $V_b(\iota)=K_b\tan(\pi\iota/2)$ with $K_b>0$~\cite{TeeEtAl2009}. The feedback law is the gradient of $V_b(\iota(\bfe))$ with respect to the error,
\begin{equation}\label{eq:fb}
\bfu^{fb}_i(t)=\frac{2}{\Delta^2}\,V_b'\big(\iota(\bfe_i(t))\big)\,\bfe_i(t).
\end{equation}
Its gain grows without bound as $|\bfe_i|$ approaches $\Delta$. The law is designed in continuous time and implemented by emulation, $\bfu^{fb}_i[k]=\bfu^{fb}_i(k\delta t)$~\cite{LailaEtAl2006}. Section~\ref{sec:analysis} shows that the envelope is preserved for a sufficiently short sampling period.

\subsection{Learning Target-Specific Feedforward Inputs}

Consider a fixed reference trajectory satisfying
Assumption~\ref{ass:reference}. For a given vector of target-specific
feedforward inputs $\bar{\bfu}_i$, we integrate the plant
dynamics~\eqref{eq:plant} with the BLF feedback law in place,
starting from the initial state $\bfx_i(0)$ fixed across trials
as specified in Assumption~\ref{ass:reset}. Evaluating the tracking
error at each target instant gives the stacked target-error vector
$\bar{\bfe}_i$ defined in~\eqref{eqn_stacked_targeted_error}.
This defines the static map
\bea
\bar{\bfe}_i=\bar{\Phi}(\bar{\bfu}_i), \label{eqn_exact_mapping}
\eea
see, for example, the discussion in~\cite{FreemanEtAl2011} to compute this mapping $\bar \Phi(\cdot)$.

The cost~\eqref{eq:cost} can therefore be written as
$J(\bar{\bfu})=\frac{\kappa}{2}|\bar{\Phi}(\bar{\bfu})|^2$,
with $J_i=J(\bar{\bfu}_i)$.
If the sampled model~\eqref{eq:plant_d} were known, the cost
gradient could be computed from the model and used to update
the corrections by gradient descent,
\begin{equation}\label{eq:gd_p2p}
\bar{\bfu}_{i+1}=\bar{\bfu}_i-\varepsilon\nabla J(\bar{\bfu}_i),
\end{equation}
where $\varepsilon>0$ is the step size. This gradient-based
ILC law~\cite{OwensEtAl2009} updates the target-specific
feedforward inputs from one trial to the next.

Let $\bar{\bfu}_l$ denote the feedforward input associated with
target $l$. The gradient of $J$ with respect to $\bar{\bfu}_l$ is
\begin{equation}\label{eq:gradient}
\nabla_l J(\bar{\bfu})
=
-\kappa\sum_{j=l}^{M-1}
\left(\frac{\partial\bfy[k^j]}{\partial\bar{\bfu}_l}\right)^{\!\top}
\bfe[k^j].
\end{equation}
The derivative $\partial\bfy[k^j]/\partial\bar{\bfu}_l$ describes
how the output at target $j$ changes with $\bar{\bfu}_l$ when
the BLF feedback law is active. The sum starts at $j=l$ because
$\bar{\bfu}_l$ is applied after the earlier targets and can
affect the outputs at target $l$ and subsequent targets through
the plant state. These derivatives can be computed from the
plant model and the feedback law. For example, when $n_h=1$,
the derivative at target $l$ is
\[
\frac{\partial\bfy[k^l]}{\partial\bar{\bfu}_l}
=
\frac{\partial\bfh}{\partial\bfx}(\bfx[k^l])\,
\bfg_d(\bfx[k^l-1]).
\]

Since the plant model is unknown, we replace the gradient-based
update~\eqref{eq:gd_p2p} with the dither-based update from
Section~\ref{sec:dither}. The update uses the cost evaluated from
the target errors measured in trial $i$ to update all $p=mM$
target-specific feedforward parameters for the next trial,
\begin{equation}\label{eq:dd_p2p}
\bar{\bfu}_{i+1}
=
\bar{\bfu}_i
+
(\varepsilon\Gamma)^{\frac12}
\big[\cos(J_i)\,\mathbf{q}_i+\sin(J_i)\,\mathbf{d}_i\big],
\end{equation}
where $J_i$ is the cost for trial $i$ and
$\mathbf{d}_i,\mathbf{q}_i\in\mathbb{R}^{mM}$ satisfy
Assumption~\ref{ass:dither}. The tracking-error envelope analysis
in Section~\ref{sec:analysis} requires the feedforward parameter
vector $\bar{\bfu}_i$ to remain bounded across trials.

Initialise $\bar{\bfu}_0=\mathbf{0}$ so that the first trial uses
only BLF feedback. For each trial $i$,
\begin{enumerate}
\item execute the task using~\eqref{eq:input}--\eqref{eq:fb},
      applying $\bar{\bfu}_{i,l}$ over the hold interval preceding
      its associated target sample $k^l$, for $l=0,\ldots,M-1$;
\item record the tracking errors at the target instants and,
      after the trial, evaluate $J_i$ using~\eqref{eq:cost};
\item compute the feedforward vector $\bar{\bfu}_{i+1}$ for
      the next trial using~\eqref{eq:dd_p2p}.
\end{enumerate}
The update uses only the cost obtained from each tracking trial
and requires no plant model, system identification, or separate
experiments for gradient estimation.

\begin{remark}
The BLF feedback law~\eqref{eq:fb} requires a sufficiently short
sampling period $\delta t$ to preserve the tracking-error envelope as shown in Proposition~\ref{prop:envelope}. Since the number of learned
feedforward parameters is $p=mM$, $\delta t$ can be chosen to
satisfy this requirement without increasing the learning dimension.
In full-trajectory P2P ILC~\cite{FreemanTan2013,LiEtAl2022},
learning a feedforward value for each input channel at every
sampling instant gives $p=mN$, which increases as $\delta t$
decreases for a fixed trial duration (Remark~\ref{rem:dimension}).
The proposed parameterisation can also be interpreted as a
basis-function representation~\cite{VanDeWijdevenBosgra2010,BolderOomen2015}.
Each basis function is the indicator of the hold interval
preceding a target, with one learned coefficient per input
channel. The hold duration $T_h$ can be specified in physical
time, with the number of samples in each hold interval determined
by $\delta t$.
\end{remark}

\subsection{Convergence Analysis}
\label{sec:analysis}

Section~\ref{sec:envelope} first establishes that continuous-time
BLF feedback keeps the tracking error within the prescribed
envelope throughout each trial. It then bounds the effect of
sampling and shows that the sampled-data implementation preserves
the same envelope, including between sampling instants, when the
sampling period is sufficiently short.
Section~\ref{sec:exact} establishes the existence and uniqueness
of an exact-tracking reference for the sampled-data loop and shows
that the target errors converge to zero across trials under the
exact-gradient update.
Section~\ref{sec:dd} uses discrete-time averaging to relate the
dither-based update to the exact-gradient update and shows that
the target errors converge to a tunable neighbourhood of zero.
The proofs are given in the Appendix.

\subsubsection{Preserving the Tracking-Error Envelope}
\label{sec:envelope}

We first consider the continuous-time loop, in which the BLF
feedback law~\eqref{eq:fb} is evaluated continuously and applied
to the plant~\eqref{eq:plant} together with the piecewise-constant
feedforward input~\eqref{eq:ff}. In the absence of feedforward
input, BLF feedback is designed to preserve the prescribed
tracking-error envelope when the initial error lies inside it,
as ensured by Assumption~\ref{ass:reset}.

The target-specific feedforward input acts as a bounded disturbance
in the tracking-error dynamics. Let $\bfe_i^c(t)$ denote the
resulting tracking error in trial $i$. As the error approaches
the envelope boundary, $V_b'$ grows without bound. The proof
of Theorem~\ref{thm:envelope} uses this property to show that
the feedback contribution to the BLF derivative dominates
the feedforward contribution near the boundary.

\begin{theorem}\label{thm:envelope}
Let $\bfe_i^c(t)$ denote the tracking error at time $t$ in trial $i$
when the BLF feedback law~\eqref{eq:fb} is evaluated continuously.
Suppose Assumptions~\ref{ass:lipschitz}--\ref{ass:reset} hold. For any $\Delta>0$, the tracking error
satisfies $|\bfe_i^c(t)|<\Delta$ for all $t\in[0,T_f]$ and all
$i\in\mathbb{N}$.
\end{theorem}

Theorem~\ref{thm:envelope} establishes that the continuous-time
tracking error stays within the prescribed envelope throughout
each trial. In the sampled-data loop, the zero-order hold (ZOH)
holds the feedback input at its sampled value until the next
sampling instant, introducing a sampling-induced disturbance
in the error dynamics. The following proposition quantifies
its effect by comparing the tracking errors of the two loops
under the same feedforward input.

\begin{proposition}\label{prop:closeness_0}
Suppose the conditions of Theorem~\ref{thm:envelope} hold.
For a given $\Delta>0$, suppose that $|\bfe_i^c(t)|<\Delta$
for all $t\in[0,T_f]$ and $i\in\mathbb{N}$. Let $\bfe_i(t)$
denote the tracking error of the sampled-data
loop~\eqref{eq:input}--\eqref{eq:fb} in trial $i$.
There exist constants $C>0$ and $\delta t_1^*>0$ such that,
for every $\delta t\in(0,\delta t_1^*)$,
\[
|\bfe_i(t)-\bfe_i^c(t)|\le C\delta t
\qquad \text{for all }t\in[0,T_f]\text{ and }i\in\mathbb{N}.
\]
Consequently, $\bfe_i(t)$ is uniformly bounded, with
\[
|\bfe_i(t)|\le B,\qquad B=\Delta+C\delta t_1^*,
\]
for all $t\in[0,T_f]$, $i\in\mathbb{N}$, and
$\delta t\in(0,\delta t_1^*)$.
\end{proposition}

The proof of Theorem~\ref{thm:envelope} provides a uniform
margin $c>0$ such that $|\bfe_i^c(t)|\le\Delta-c$.
Proposition~\ref{prop:closeness_0} bounds the deviation due to
sampling by $C\delta t$. The triangle inequality gives
\[
|\bfe_i(t)|
\le |\bfe_i^c(t)|+|\bfe_i(t)-\bfe_i^c(t)|
\le \Delta-c+C\delta t.
\]
Choosing the sampling period so that $C\delta t<c$ yields
the following envelope guarantee for the sampled-data loop.

\begin{proposition}\label{prop:envelope}
Suppose the conditions of Proposition~\ref{prop:closeness_0} hold. Then there exists
$\delta t^*\in(0,\delta t_1^*)$ such that, for every $\delta t\in(0,\delta t^*]$,
$|\bfe_i(t)|<\Delta$ for all $t\in[0,T_f]$ and all $i\in\mathbb{N}$.
Hence objective~(O1) holds in every trial.
\end{proposition}

\begin{remark}
Combining Theorem~\ref{thm:envelope} with
Proposition~\ref{prop:closeness_0} shows that, for a sufficiently
small sampling period, the tracking error stays within the
prescribed envelope throughout each trial, including between
sampling instants. This guarantee is important because small
tracking errors at the sampling instants can coexist with
significant intersample deviations~\cite{OomenEtAl2009}.
\end{remark}

\subsubsection{Convergence at the Target Instants When $\bar{\Phi}(\cdot)$ Is Known}
\label{sec:exact}

If the target-error map $\bar{\Phi}$ defined
in~\eqref{eqn_exact_mapping} is known, we can compute the gradient
of the tracking cost as
\[
\nabla J(\bar{\bfu})
=\kappa D\bar{\Phi}(\bar{\bfu})^\top\bar{\Phi}(\bar{\bfu}),
\]
where $D\bar{\Phi}$ denotes the Jacobian of $\bar{\Phi}$. By Assumption~\ref{ass:rd1}, the plant~\eqref{eq:plant} has relative
degree one. In the sampled-data model, the current control input
$\bfu_i[k]$ affects the output $\bfy_i[k+1]$. Thus, when computing
the gradient with respect to $\bfu_i[k]$, we shift the output index
one step ahead. In particular, for the target output $\bfy_i[k^l]$,
the corresponding input is $\bfu_i[k^l-1]$.

For the exact-gradient analysis, we set $n_h=1$ and apply the
feedforward correction for target $l$ at $k=k^l-1$. This timing
allows us to construct the sampled-data reference trajectory in
chronological order by solving for the correction that matches
the prescribed output at each target, with the earlier corrections
held fixed.

The following proposition establishes that this construction yields
a unique reference triple when each target equation has a unique
solution.

\begin{proposition}\label{prop:ref}
Let $n_h=1$ and $\delta t\in(0,\delta t^*]$. Suppose that, for each
target $l$, once the corrections for the earlier targets are fixed,
there is a unique correction $\bar{\bfu}_{r,l}$ applied at
$k=k^l-1$ that yields $\bfy_r^d[k^l]=\bfy_r(t^l)$. Then the
sampled-data loop~\eqref{eq:plant_d},
\eqref{eq:input}--\eqref{eq:fb}, starting from $\bfx_r^d[0]=\bfx_r(0)$,
generates a unique reference triple
$(\bfy_r^d[k],\bfx_r^d[k],\bfu_r^d[k])$ that matches the prescribed
output at every target. The reference input is the BLF feedback
input with $\bar{\bfu}_{r,l}$ added at $k=k^l-1$ for
$l=0,\ldots,M-1$.
\end{proposition}

To construct the reference triple, we propagate the closed-loop
dynamics forward from $\bfx_r(0)$. At $k=k^l-1$, the initial state
and the corrections for the earlier targets determine the current
state. We solve the one-step target equation for $\bar{\bfu}_{r,l}$
and continue to the next target. This gives the stacked reference
correction
\[
\bar{\bfu}_r=
[\bar{\bfu}_{r,0}^{\top},\ldots,
 \bar{\bfu}_{r,M-1}^{\top}]^{\top}.
\]
By construction, $\bar{\Phi}(\bar{\bfu}_r)=\mathbf{0}$. The following
theorem establishes convergence of the target errors when the
exact-gradient update is initialised near $\bar{\bfu}_r$.

\begin{theorem}\label{thm:exact}
Let $n_h=1$ and $\delta t\in(0,\delta t^*]$, and suppose that
Assumptions~\ref{ass:lipschitz}--\ref{ass:reset} and the hypotheses of
Proposition~\ref{prop:ref} hold. Assume that the target-error map
$\bar{\Phi}$ is continuously differentiable near $\bar{\bfu}_r$ and
that, for each target $l$, the one-step Jacobian of $\bfy_r^d[k^l]$
with respect to $\bar{\bfu}_{r,l}$ is nonsingular along the
reference trajectory. Then, for all sufficiently small
$\varepsilon>0$ and all initial corrections $\bar{\bfu}_0$
sufficiently close to $\bar{\bfu}_r$, the exact-gradient
update~\eqref{eq:gd_p2p} yields
\[
\lim_{i\to\infty}\bfe_i[k^l]=\mathbf{0},
\qquad l=0,1,\ldots,M-1.
\]
\end{theorem}

A correction applied before one target can affect later targets through
the plant state. By causality, the Jacobian $D\bar{\Phi}(\bar{\bfu}_r)$
is block lower triangular, with nonsingular diagonal blocks given by
the one-step target-error Jacobians. It is therefore nonsingular.
Since $\bar{\Phi}(\bar{\bfu}_r)=\mathbf{0}$, the gradient of the
quadratic target-error cost satisfies
\[
\nabla J(\bar{\bfu}_r+\mathbf{z})
=
\kappa D\bar{\Phi}(\bar{\bfu}_r)^\top
       D\bar{\Phi}(\bar{\bfu}_r)\mathbf{z}
+o(|\mathbf{z}|).
\]
The matrix multiplying $\mathbf{z}$ is positive definite. For
sufficiently small $\varepsilon>0$, the exact-gradient update is
therefore locally contractive towards $\bar{\bfu}_r$. The iterates
remain in a neighbourhood of $\bar{\bfu}_r$ and the target errors
converge to zero.

\begin{remark}\label{rem:hold}
Theorem~\ref{thm:exact} considers a one-sample hold ($n_h=1$).
In Sections~\ref{sec:simulation} and~\ref{sec:experiment}, each
target-specific feedforward value is held constant for $n_h>1$
sampling periods, while the feedback is evaluated at every
sampling instant.
\end{remark}

\subsubsection{Convergence at the Target Instants When $\bar{\Phi}(\cdot)$ Is Unknown}
\label{sec:dd}

When the target-error map $\bar{\Phi}$  in~\eqref{eqn_exact_mapping} is unknown, we use the
dither-based update to approximate the ideal gradient iteration as presented in Section~\ref{sec:dither}.
The averaging result establishes closeness over a finite horizon.
To extend the convergence analysis to arbitrarily many trials, we
impose the following regularity conditions on the cost, as in the
full-trajectory analysis of~\cite{LiEtAl2022}.

Suppose that the target-error map $\bar{\Phi}$ is twice continuously
differentiable near $\bar{\bfu}_r$. By Proposition~\ref{prop:ref},
$\bar{\Phi}(\bar{\bfu}_r)=\mathbf{0}$. For the quadratic target-error
cost, this gives
\[
\nabla J(\bar{\bfu}_r)=\mathbf{0},\qquad
\nabla^2 J(\bar{\bfu}_r)
=\kappa D\bar{\Phi}(\bar{\bfu}_r)^\top
        D\bar{\Phi}(\bar{\bfu}_r).
\]
The one-step target-error Jacobians form the diagonal blocks of
the block lower triangular matrix $D\bar{\Phi}(\bar{\bfu}_r)$.
Since these blocks are nonsingular, $\nabla^2 J(\bar{\bfu}_r)$
is positive definite. By continuity of the Hessian, there exist
$r>0$ and constants $0<\mu_J\leq\ell$ such that
\[
\mu_J I\preceq\nabla^2 J(\bar{\bfu})\preceq\ell I
\qquad\text{for all }
\bar{\bfu}\in B_r(\bar{\bfu}_r).
\]
Hence $J$ is strongly convex and $\ell$-smooth on
$B_r(\bar{\bfu}_r)$, and $\bar{\bfu}_r$ is its unique minimiser
on that ball.

The following theorem shows that, for a sufficiently small learning
step, the dither-based update achieves any prescribed asymptotic
target-error tolerance while maintaining the tracking-error envelope
throughout every trial.

\begin{theorem}\label{thm:dd}
Let Assumptions~\ref{ass:lipschitz}--\ref{ass:dither} hold, let
$\delta t\in(0,\delta t^*]$, and set $\Gamma=KC_2^{-1}$.
For any $\Delta_e>0$ and $\nu>0$, there exists $\varepsilon^*>0$
such that, for every $\varepsilon\in(0,\varepsilon^*]$, there is a
class-$\mathcal{KL}$ function $\beta$ with the following property.
If $|\bar{\bfe}_0|\leq\Delta_e$, then the
update~\eqref{eq:dd_p2p} satisfies
\begin{equation}\label{eq:spa}
|\bfe_i[k^l]|
\leq
\max\!\left\{\beta\!\left(|\bar{\bfe}_0|,\varepsilon i\right),\nu\right\}
\end{equation}
for all $i\in\mathbb{N}$ and $l=0,\ldots,M-1$. Moreover,
$|\bfe_i(t)|<\Delta$ for all $t\in[0,T_f]$ and all $i\in\mathbb{N}$.
\end{theorem}

The inequality~\eqref{eq:spa} is semi-global practical convergence: the target errors converge to a neighbourhood of zero whose size $\nu$ can be made arbitrarily small by reducing $\varepsilon$, from initial target errors in an arbitrarily large set. Together, Proposition~\ref{prop:envelope} and Theorem~\ref{thm:dd} establish objectives (O1) and (O2).

\begin{remark}\label{rem:tradeoff}
The time scale of~\eqref{eq:spa} is $\varepsilon i$, so a smaller $\varepsilon$ slows learning but allows a smaller residual $\nu$, whereas a larger $\varepsilon$ speeds up learning at the price of a larger residual. This trade-off is visible in Section~\ref{sec:simulation}.
\end{remark}

\section{Simulation Results}
\label{sec:simulation}
This section presents two simulation examples to assess learning speed, tracking accuracy, and satisfaction of the tracking-error constraint.
Example~1 uses a linear plant and considers three cases.
First, with an accurate plant model, we compare model-based P2P ILC, which applies the exact-gradient update~\eqref{eq:gd_p2p}, with dither-based P2P ILC~\eqref{eq:dd_p2p}.
Second, we introduce modelling uncertainty to test whether dither-based P2P ILC still achieves the required tracking accuracy when the model-based update fails to do so.
Third, we compare dither-based P2P ILC with a dither-based full-grid ILC baseline~\cite{LiEtAl2022}, which learns feedforward inputs on a grid covering the entire trial.
At comparable tracking accuracy, we measure learning speed by the number of trials needed for the target error to enter and remain within tolerance for the rest of the simulation.

Example~2 uses a nonlinear plant whose model is not used by the controller.
It examines how the envelope $\Delta$, the sampling period $\delta t$ and the learning parameter $\varepsilon$ affect the proposed data-driven optimisation-based P2P ILC: $\Delta$ bounds the tracking error and sets the stiffness of the feedback, $\delta t$ determines whether the envelope is preserved between samples, and $\varepsilon$ trades the speed of learning against the accuracy achieved after learning.

In both examples, each trial lasts 2~s, with target instants $t^0=0.5$~s and $t^1=1.5$~s and a target-error tolerance of $\nu=0.1$.
The feedback law~\eqref{eq:fb} is evaluated every $\delta t=0.01$~s, and the control input is held constant between feedback samples.
Each target-specific feedforward correction is held over the $T_h=0.5$~s immediately preceding its target ($n_h=50$).
Every trial starts from $\bfx_i(0)=\mathbf{0}$, and trial~0 uses feedback only ($\bar{\bfu}_0=\mathbf{0}$).

The tracking error is recorded at every feedback sample in all trials and at 1-ms intervals in the trials shown in the time traces.
To illustrate the role of the sampling period in Proposition~\ref{prop:envelope}, we also test $\delta t=0.05$~s in Example~1 and $\delta t=0.1$~s in Example~2 (Fig.~\ref{fig:ex2tune}(c)).
At these larger sampling periods, the tracking error exceeds the prescribed envelope in trial~0 in both examples.

\begin{figure*}[htb!]
\centering
\subfloat[]{\includegraphics[width=0.48\textwidth]{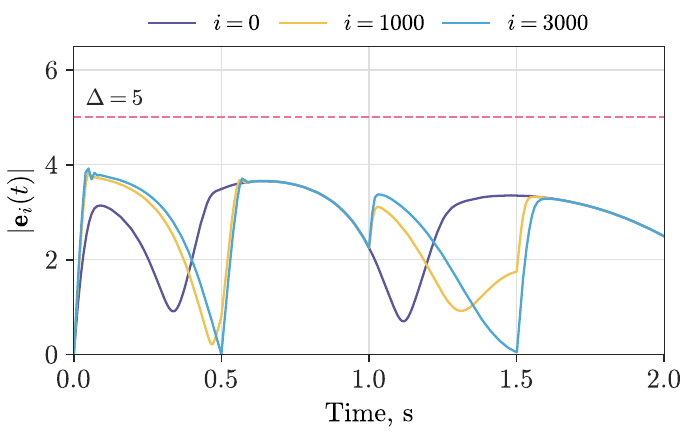}}\hfill
\subfloat[]{\includegraphics[width=0.48\textwidth]{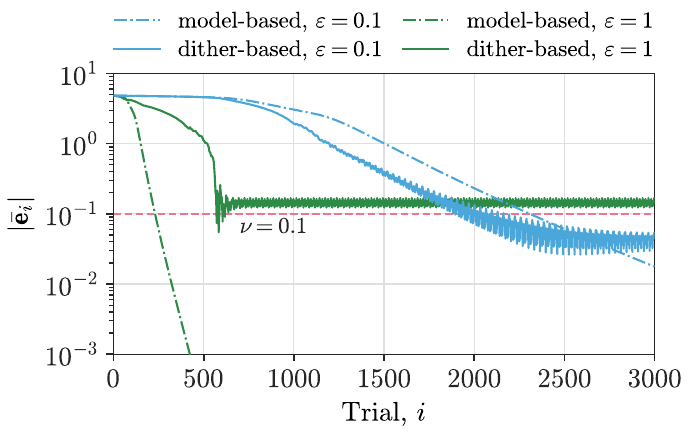}}
\caption{Example 1, Case 1 (accurate model).
(a) Tracking error $|\bfe_i(t)|$ of dither-based P2P ILC with $\varepsilon=0.1$ in trials 0, 1000 and 3000; the dashed line is the envelope.
(b) Stacked target error $|\bar{\bfe}_i|$ of model-based (dash-dotted) and dither-based (solid) P2P ILC with $\varepsilon=0.1$ and $\varepsilon=1$; the dashed line is the tolerance $\nu$.}
\label{fig:case1}
\end{figure*}

\begin{figure*}[htb!]
\centering
\subfloat[]{\includegraphics[width=0.48\textwidth]{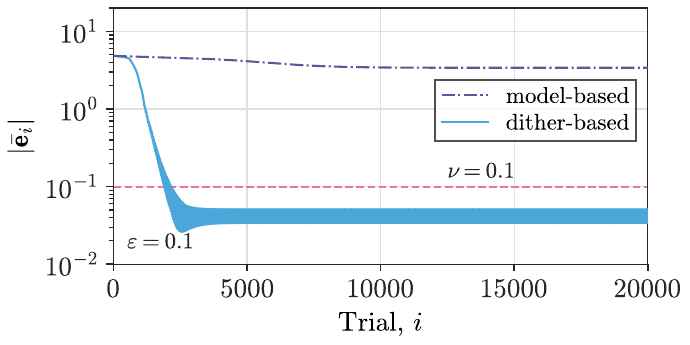}}\hfill
\subfloat[]{\includegraphics[width=0.48\textwidth]{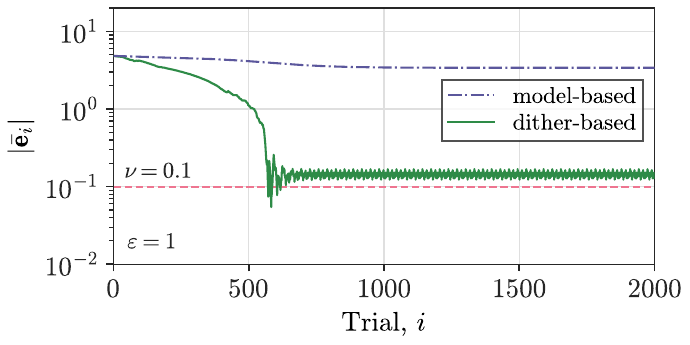}}
\caption{Example 1, Case 2 (model with input matrix $0.5B$): stacked target error $|\bar{\bfe}_i|$ of model-based (dash-dotted) and dither-based (solid) P2P ILC.
(a) $\varepsilon=0.1$.
(b) $\varepsilon=1$.
The two horizontal axes cover the same range of $\varepsilon i$; the dashed line is the tolerance $\nu$.}
\label{fig:case2}
\end{figure*}

\subsection{Example 1: Linear Time-Invariant System}

For the first simulation example, we specialise the nonlinear plant in~\eqref{eq:plant} to a linear time-invariant system by setting $\bff(\bfx)=A\bfx$, $\bfg(\bfx)=B$, and $\bfh(\bfx)=C\bfx$.
The resulting dynamics are $\dot{\bfx}=A\bfx+B\bfu$ and $\bfy=C\bfx$, with
\begin{equation*}
A=\begin{bmatrix}0.8&0\\0&-1.2\end{bmatrix},\quad
B=\begin{bmatrix}0.7&0.8\\0&1\end{bmatrix},\quad
C=\begin{bmatrix}1&0.2\\0.2&1\end{bmatrix}.
\end{equation*}
The plant is open-loop unstable because $A$ has an eigenvalue at $0.8$.
For this plant, the matrix $(\partial\bfh/\partial\bfx)\bfg$ in Assumption~\ref{ass:rd1} is $CB$.
The smallest eigenvalue of its symmetric part is approximately $0.315$, so the assumption holds with $C_0=0.31$.
The plant was propagated using the exact zero-order-hold discretisation over $1$-ms substeps, with the control input held constant between feedback updates.

The reference trajectory is $\bfy_r(t)=[20\sin(4t),\,20\sin^3(2t)]^\top$.
The prescribed envelope is $\Delta=5$, the barrier function is $V_b(\iota)=200\tan(\pi\iota/2)$, and $\kappa=20$.
With feedback alone in trial~0, the stacked target error is $|\bar{\bfe}_0|=4.8$.
In all trials of the three cases below, the tracking-error norm recorded at the feedback samples stayed below $4.0$, leaving a margin of at least $1.0$ to the prescribed envelope.

Model-based P2P ILC uses the update~\eqref{eq:gd_p2p} with the gradient~\eqref{eq:gradient}: the target errors are measured in each trial, and the sensitivities $\partial\bfy[k^j]/\partial\bar{\bfu}_l$ are computed from a plant model by central differences.
Dither-based P2P ILC uses the update~\eqref{eq:dd_p2p} with the dither family~\eqref{eq:dither_family} for $p=4$ ($K=32$) and does not use a model.
In Cases~1 and~2, both methods are run with the same two values, $\varepsilon=0.1$ and $\varepsilon=1$.

\textit{Case 1 (accurate model):} The model is the plant itself, so~\eqref{eq:gradient} is the exact gradient.
Fig.~\ref{fig:case1}(b) shows that model-based P2P ILC drives the stacked target error towards zero, as predicted by Theorem~\ref{thm:exact}.
With $\varepsilon=1$, the error falls below $\nu$ at trial 230 and below $10^{-6}$ by trial 734.
With $\varepsilon=0.1$, it falls below $\nu$ at trial 2309 and is still decreasing in trial 3000, where it is $0.018$.
Dither-based P2P ILC also converges, but its error settles at a nonzero level caused by the dithers, as predicted by Theorem~\ref{thm:dd}.
With $\varepsilon=0.1$, it stays below $\nu$ from trial 2163 onward, after a similar number of trials as the model-based update, and its mean over the last 500 trials is $0.045$.
With $\varepsilon=1$, it drops below $0.2$ within about 570 trials but then fluctuates around $0.14$, above the tolerance.
This is the trade-off described in Remark~\ref{rem:tradeoff}: a larger $\varepsilon$ learns faster but leaves a larger residual.
Fig.~\ref{fig:case1}(a) shows the tracking error of dither-based P2P ILC with $\varepsilon=0.1$ in trials 0, 1000 and 3000.
In trial 0, the error is far from zero at the targets.
As learning proceeds, it nearly vanishes at $t=0.5$~s and $1.5$~s, whereas between the targets it is regulated by the feedback.

\textit{Case 2 (model uncertainty):} The plant and all settings are as in Case~1, except that the model used by model-based P2P ILC has the input matrix $0.5B$; that is, it underestimates the input gain by half.
Dither-based P2P ILC does not use the model, so its results are those of Case~1.
Fig.~\ref{fig:case2} shows the results for $\varepsilon=0.1$ and $\varepsilon=1$.
Model-based P2P ILC does not reach the tolerance.
It removes the error at the second target but stops with an error of about $3.4$ at the first target, where the gradient computed with the model sensitivities is zero although the measured error is not.
The stacked target error levels off at $3.40$ after about 1000 trials for $\varepsilon=1$ and after about 10{,}000 trials for $\varepsilon=0.1$.
Since the final error does not depend on $\varepsilon$, the failure is caused by the model error rather than by the choice of $\varepsilon$.
Dither-based P2P ILC with $\varepsilon=0.1$ stays below the tolerance from trial 2163 onward.
In further runs, model-based P2P ILC reached the tolerance when the model underestimated the input gain by 35\% or less or overestimated it by up to a factor of three, and stopped above the tolerance when the gain was underestimated by 40\% or more.

\begin{figure}[!t]
\centering
\includegraphics[width=\columnwidth]{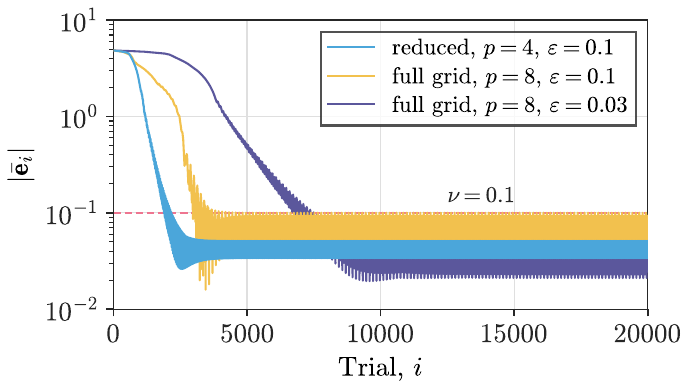}
\caption{Example 1, Case 3: stacked target error $|\bar{\bfe}_i|$ with the reduced parameterisation ($p=4$, $\varepsilon=0.1$) and with the feedforward learned on the full 0.5-s grid ($p=8$, $\varepsilon=0.1$ and $0.03$).}
\label{fig:case3}
\end{figure}

\begin{figure*}[!t]
\centering
\subfloat[]{\includegraphics[width=0.48\textwidth]{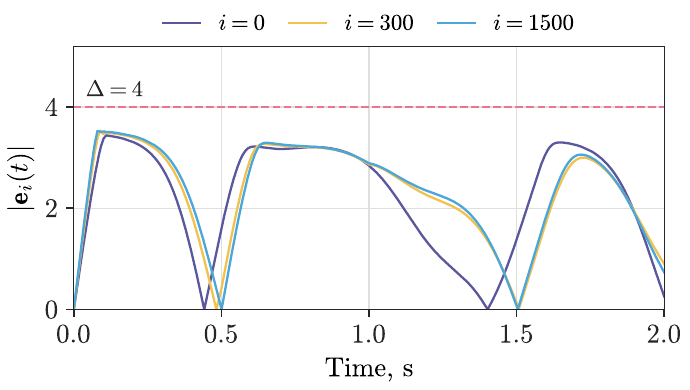}}\hfill
\subfloat[]{\includegraphics[width=0.48\textwidth]{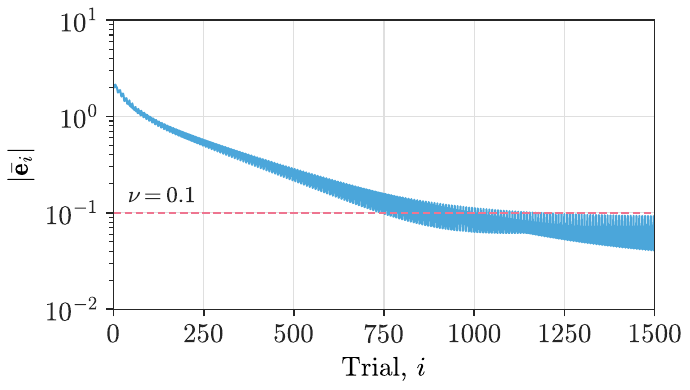}}
\caption{Example 2 (nonlinear plant, dither-based learning with $\varepsilon=0.05$).
(a) Tracking error $|e_i(t)|$ in trials 0, 300 and 1500.
(b) Stacked target error $|\bar{\bfe}_i|$.}
\label{fig:ex2}
\end{figure*}

\textit{Case 3 (full-grid baseline):} We compare the reduced parameterisation with the full-grid baseline, which assigns one feedforward value per input channel to every 0.5-s interval of the trial.
Both designs use the same feedback, cost and learning update.
The grid contains the two hold intervals of the reduced design and adds the intervals $[0.5,1)$~s and $[1.5,2]$~s, and the reduced design is the dither-based P2P ILC of Cases~1 and~2.
In each design, we assign the dither sequences in~\eqref{eq:dither_family} by time interval and then by input channel.
The full grid has eight parameters and a dither period of 512 trials, compared with four parameters and 32 trials for the reduced design.
Fig.~\ref{fig:case3} shows that, with $\varepsilon=0.1$, the stacked target error first fell below the tolerance at trial 1896 for the reduced design and trial 2971 for the full grid.
The mean errors over the final 2000 trials were $0.043$ and $0.073$, respectively.
With $\varepsilon=0.03$, the full grid achieved a comparable mean error ($0.040$).
Its error stayed below the tolerance for the remainder of the 20{,}000-trial run from trial 7491, compared with trial 2163 for the reduced design at $\varepsilon=0.1$ (about 3.5 times as many trials).
These results show that, at a similar mean target error, the reduced design stayed below the tolerance sooner and showed smaller dither-induced error fluctuations.

\subsection{Example 2: Nonlinear System}

\begin{figure*}[htb!]
\centering
\subfloat[]{\includegraphics[width=0.48\textwidth]{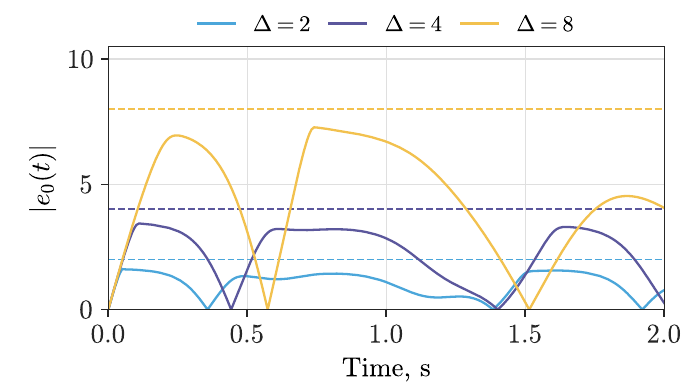}}\hfill
\subfloat[]{\includegraphics[width=0.48\textwidth]{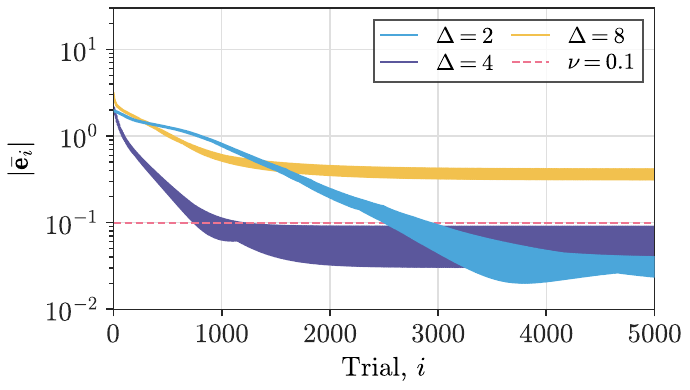}}\\
\subfloat[]{\includegraphics[width=0.48\textwidth]{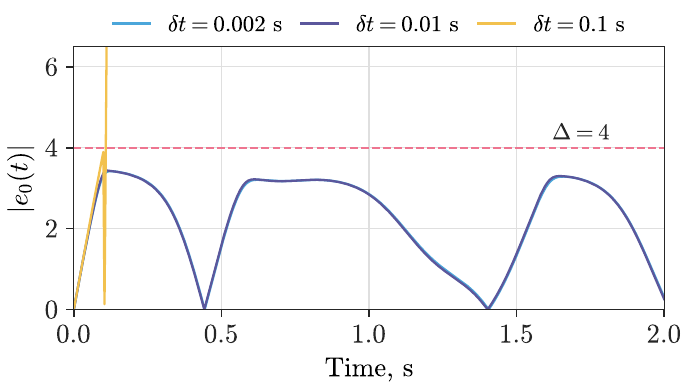}}\hfill
\subfloat[]{\includegraphics[width=0.48\textwidth]{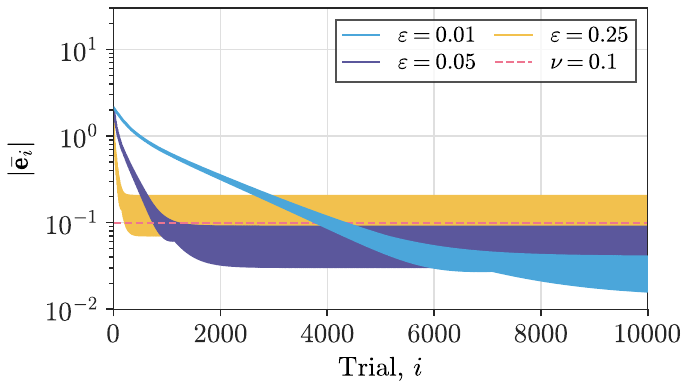}}
\caption{Example 2, effect of the tuning parameters; one parameter is changed at a time from $\Delta=4$, $\delta t=0.01$~s and $\varepsilon=0.05$.
(a) Tracking error $|e_0(t)|$ in trial 0 for $\Delta=2$, $4$ and $8$; the dashed lines are the envelopes.
(b) Stacked target error $|\bar{\bfe}_i|$ for $\Delta=2$, $4$ and $8$.
(c) Tracking error $|e_0(t)|$ in trial 0 for $\delta t=0.002$, $0.01$ and $0.1$~s; for $\delta t=0.1$~s, the error leaves the envelope at $t=0.11$~s.
(d) Stacked target error $|\bar{\bfe}_i|$ for $\varepsilon=0.01$, $0.05$ and $0.25$.}
\label{fig:ex2tune}
\end{figure*}

Consider a single-link manipulator~\cite{Xu1997}.
Let $x_1=\theta$ be the joint angle, $x_2=\dot\theta$ the angular velocity and $u$ the applied torque.
With $\bfx=[x_1,x_2]^\top$, the dynamics take the form~\eqref{eq:plant}, $\dot{\bfx}=\bff(\bfx)+\bfg(\bfx)u$ and $y=h(\bfx)$, where
\begin{equation*}
\bff(\bfx)=\begin{bmatrix}x_2\\a\sin x_1\end{bmatrix},
\qquad
\bfg(\bfx)=\begin{bmatrix}0\\b\end{bmatrix},
\qquad
h(\bfx)=x_2.
\end{equation*}
The coefficients are
\begin{equation*}
a=\frac{(0.5M_1+M_2)gl_e}{Q},\qquad
b=\frac{1}{Q},\qquad
Q=M_2l_e^2+\frac{M_1l_e^2}{3}.
\end{equation*}
With $M_1=2$~kg, $M_2=4$~kg, $l_e=0.5$~m and $g=9.8$~m/s$^2$, we obtain $Q=1.1667$~kg\,m$^2$.
Since the output is angular velocity, $(\partial h/\partial\bfx)\bfg(\bfx)=b>0$.
Thus the system has relative degree one and satisfies Assumption~\ref{ass:rd1}.

The plant was integrated with a fourth-order Runge--Kutta method with a 1-ms step.
The reference is $y_r(t)=10\sin(4t)$, the envelope is $\Delta=4$, the barrier function is $V_b(\iota)=10\tan(\pi\iota/2)$ and $\kappa=4$.
The dither-based update~\eqref{eq:dd_p2p} is used with $\varepsilon=0.05$ and $p=2$ ($K=8$).

Fig.~\ref{fig:ex2}(a) shows that the error stays inside the envelope in trials 0, 300 and 1500, with a largest recorded error of $3.54$ over all trials (a margin of $0.46$), and that in trial 1500 it nearly vanishes at the targets.
Fig.~\ref{fig:ex2}(b) shows that the stacked target error decreases from $2.1$ to below $\nu$ within about 750 trials and remains below it from trial 1179 onward, in agreement with Theorem~\ref{thm:dd}.

\textit{Effect of the tuning parameters:} Fig.~\ref{fig:ex2tune} shows the effect of the envelope $\Delta$, the sampling period $\delta t$ and the learning parameter $\varepsilon$.
Each is set to a smaller and a larger value, while the other settings are kept as above ($\Delta=4$, $\delta t=0.01$~s and $\varepsilon=0.05$).
The hold interval $T_h=0.5$~s is also kept, so that $p=2$ in all runs.

With $\Delta=2$ and $\Delta=8$, the largest recorded errors over all trials are $1.81$ and $7.28$, so the error stays inside each envelope (Fig.~\ref{fig:ex2tune}(a)).
The feedback gain near zero error is $\pi K_b/\Delta^2$, so a smaller $\Delta$ also makes the feedback stiffer and the target errors less sensitive to the corrections.
With $\Delta=2$, the stacked target error stays below $\nu$ from trial 2923 onward, compared with trial 1179 for $\Delta=4$, and its mean over the last 500 of 5000 trials is $0.031$, compared with $0.063$ (Fig.~\ref{fig:ex2tune}(b)).
With $\Delta=8$, the target errors respond more strongly to the corrections and to the dithers, and the stacked target error fluctuates around $0.35$, above the tolerance.

With $\delta t=0.002$~s, the tracking error is almost the same as with $\delta t=0.01$~s (Fig.~\ref{fig:ex2tune}(c)), and the stacked target error stays below $\nu$ from the same trial, 1179, because the learning problem, with $p=2$, does not change with $\delta t$.
With $\delta t=0.1$~s, the error at the first sample is $3.89$, close to the envelope, where the barrier feedback is large.
Holding this input for $0.1$~s drives the error out of the envelope at $t=0.11$~s in trial 0, which illustrates why Proposition~\ref{prop:envelope} requires a sufficiently short sampling period.
With $\delta t=0.025$~s, the error stays inside the envelope in all trials, but learning stops at a local minimum of the cost with $|\bar{\bfe}_i|\approx0.98$.
Corrections that remove the error at the first target exist, but they are separated from the initial correction by corrections for which the sampled feedback no longer keeps the error inside the envelope.
This sampling period is therefore too long for the corrections that learning requires.

With $\varepsilon=0.25$, the stacked target error first falls below $\nu$ at trial 219 but then fluctuates around $0.14$.
With $\varepsilon=0.01$, it stays below $\nu$ from trial 4319 onward and settles at about $0.029$, compared with $0.063$ for $\varepsilon=0.05$ (Fig.~\ref{fig:ex2tune}(d)).
This is the trade-off described in Remark~\ref{rem:tradeoff}.

\section{Experimental Results}
\label{sec:experiment}

The experiments evaluate the robustness of the proposed data-driven
P2P ILC by testing whether it improves tracking accuracy at the target
instants without relying on a robot model. We also examine whether the
measured tracking error remains within the prescribed envelope
throughout each trial as the feedforward inputs are updated across
trials. The experiments were conducted on the ArmMotus M2 (Fourier
Intelligence, Shanghai, China), a commercial upper-limb rehabilitation
robot that has been used in clinical studies~\cite{LiuEtAl2024}.

\subsection{Setup}
\begin{figure}[htb!]
\centering
\includegraphics[width=0.85\columnwidth]{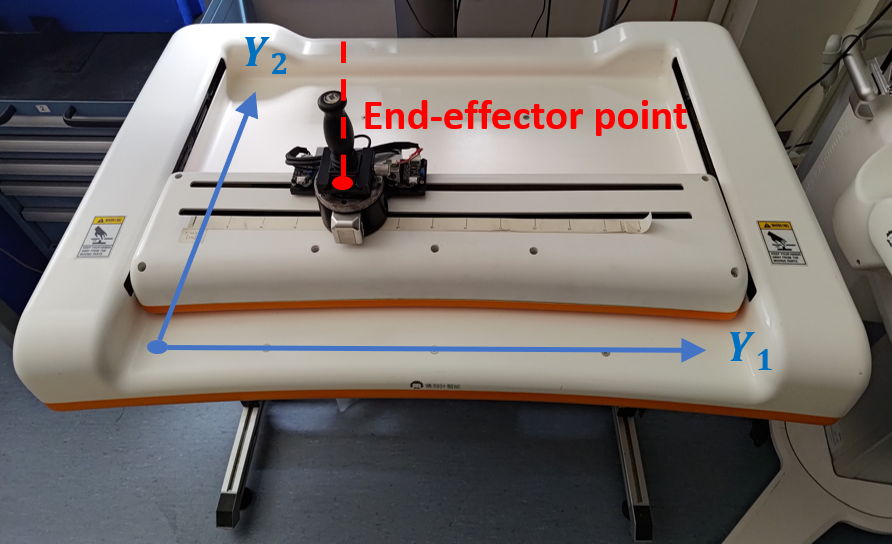}
\caption{ArmMotus M2 used as a two-axis motion platform; $Y_1$ and $Y_2$ denote the two axes.}
\label{fig:m2}
\end{figure}

The ArmMotus M2 serves as a two-axis motion platform in these experiments
(Fig.~\ref{fig:m2}). Its end effector moves in a horizontal plane within
a $0.575~\mathrm{m}\times 0.401~\mathrm{m}$ workspace. Each axis is
driven by a brushless DC motor. The actuators and sensors are sampled
every 1~ms, and the position and force resolutions are $0.003$~mm and
$0.06$~N, respectively. All controllers were implemented in C++ using
the CANopen Robot Controller (CORC) framework~\cite{FongEtAl2022}.

The inputs are the motor forces, and the outputs are the end-effector
positions along the two axes. Each axis behaves approximately as a
mass driven by the motor force and subject to unknown friction, so
the continuous-time force-to-position dynamics have relative degree
two. Under a zero-order hold, the force applied during one sampling
interval affects the position at the next sample for a sufficiently
short sampling period, so the sampled model has relative degree one.
A target-specific feedforward input in~\eqref{eq:ff} therefore affects
the position at its associated target, and the feedforward inputs are
learned using~\eqref{eq:dd_p2p}.

Each trial lasts $T_f=10$~s. The reference positions along the two
axes are given in metres by
\begin{equation*}
y_{1,r}(t)=0.04t+0.1,\qquad
y_{2,r}(t)=\frac{0.3}{1+e^{-(t-5)}}+0.1.
\end{equation*}
At the start of each trial, the end effector is positioned at
$\bfy_i(0)=\bfy_r(0)$. The three target instants are $2.5$, $5$,
and $7.5$~s. The feedback law runs at 500~Hz ($\delta t=2$~ms).

The learning law updates $p=6$ feedforward corrections, one per axis
and target. Each correction is held constant over the $0.1$-s interval
immediately preceding its target, spanning 50 feedback sampling periods.
This hold interval gives the motors time to respond. A correction
applied for a single $2$-ms period may have little effect on the
end-effector position at the target instant. The experimental settings
are summarised in Table~\ref{tab:exp}.

\begin{table}[!t]
\centering
\caption{Experimental Settings}
\label{tab:exp}
\begin{tabular}{@{}ll@{}}
\toprule
Item & Value\\
\midrule
Trial duration $T_f$ & 10 s\\
Targets $t^0,t^1,t^2$ & 2.5, 5, 7.5 s\\
Envelope $\Delta$ & 20 mm\\
Target tolerance $\nu$ & 7 mm\\
Actuator and sensor sampling & 1 ms\\
Feedback sampling period $\delta t$ & 2 ms (nominal)\\
Barrier function $V_b(\iota)$ & $K_b\tan(\pi\iota/2)$, $K_b=1000$~N\,mm\\
Hold interval $T_h$ & 0.1 s ($n_h=50$)\\
Learned parameters $p$ & 6 (dither period $K=128$)\\
Learning parameter $\varepsilon$ & 0.01\\
Cost $J_i$ & $\frac{\kappa}{2}|\bar{\bfe}_i|^2$, $\kappa=0.1$~mm$^{-2}$\\
Number of trials & 200\\
\bottomrule
\end{tabular}
\end{table}

\begin{figure*}[htb!]
\centering
\subfloat[]{\includegraphics[width=0.48\textwidth]{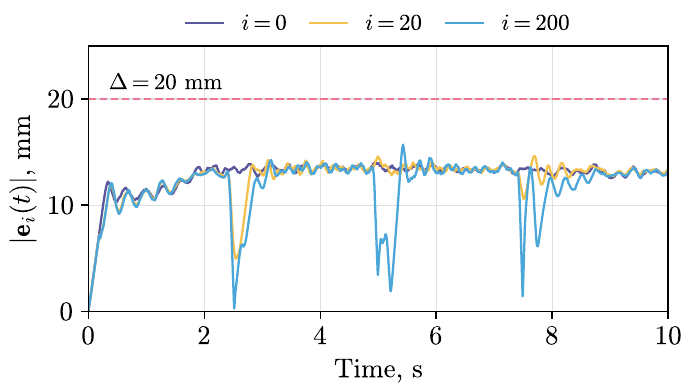}}\hfill
\subfloat[]{\includegraphics[width=0.48\textwidth]{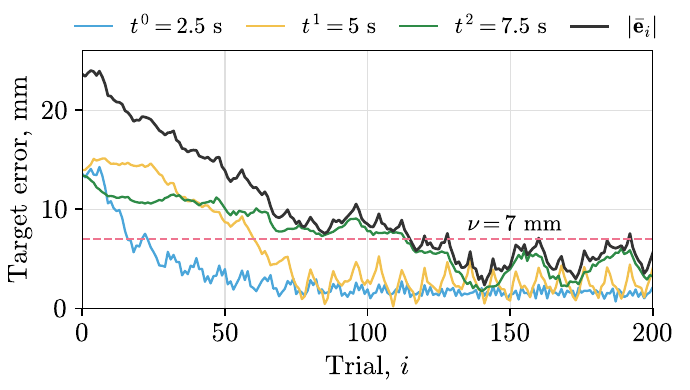}}
\caption{Experiment on the ArmMotus M2. (a) Tracking error $|\bfe_i(t)|$ in trials 0, 20 and 200; the dashed line is the envelope $\Delta=20$~mm. (b) Error $|\bfe_i(t^l)|$ at each target and stacked target error $|\bar{\bfe}_i|$ over 200 trials; the dashed line is the tolerance $\nu=7$~mm for the individual targets.}
\label{fig:exp}
\end{figure*}

\subsection{Results}
Fig.~\ref{fig:exp}(a) shows the tracking error throughout trials~0,
20, and~200. In trial~0, with feedback alone, the error stays between
approximately 11 and 14~mm after the initial transient. The errors at
the three targets are 13.6, 14.0, and 13.4~mm, respectively. As the
feedforward inputs are learned, the error decreases near the targets.
Away from the intervals where the learned inputs are applied, feedback
continues to regulate the tracking error. The maximum measured errors
in trials~0, 20, and~200 are 14.0, 14.6, and 15.7~mm, respectively,
all within the prescribed 20-mm envelope.

Fig.~\ref{fig:exp}(b) shows the tracking error at each target over
successive trials. The first, second, and third target errors stay
below the 7-mm tolerance from trials~23, 61, and~114, respectively.
Thus, all three errors stay below tolerance from trial~114 onward.
By trial~200, the individual target errors are 2.1, 4.1, and 3.2~mm.
The stacked target error $|\bar{\bfe}_i|$, which determines the cost
$J_i=\frac{\kappa}{2}|\bar{\bfe}_i|^2$ used by the update, has decreased from 23.6 to 5.6~mm. From approximately trial~80, the second target error
exhibits spikes at eight-trial intervals, matching one of the dither
periods in~\eqref{eq:dither_family}. The 200 trials correspond to
approximately 33~min of motion, excluding the time needed to return
to the starting position between trials.

\subsection{Discussion}

With feedback alone, the tracking errors at the three targets were
comparable to those along the rest of the motion. Learning six
target-specific feedforward parameters reduced the target errors
from about 14~mm to 2--4~mm without a robot model, a system
identification experiment, or dedicated gradient estimation trials.
The feedback, updated every 2~ms, kept the measured tracking error
within the 20-mm envelope in the trials shown in Fig.~\ref{fig:exp}(a).

The six-parameter design uses a common dither period of 128 trials.
Parameterising the feedforward input on a 0.1-s grid over the entire
10-s motion would require 200 parameters across the two axes, making
the same dither mechanism impractical (Remark~\ref{rem:dimension}).
All three target errors stayed below the 7-mm tolerance from
trial~114 onward. The number of trials needed to reach the required
accuracy is relevant when commissioning a motion that will be
repeated many times.

\section{Conclusion}
\label{sec:conclusion}

Iterative learning control (ILC) uses data from earlier trials to
improve tracking on a repeated task. In point-to-point (P2P) tracking,
high accuracy is required at prescribed target instants, and the
tracking error must remain within a prescribed envelope throughout
the motion. The proposed data-driven optimisation-based P2P ILC
method exploits this structure by learning one feedforward correction
per input channel and target. Trial-to-trial dithers provide gradient
information from measured target errors without a plant model,
reducing the learning problem from $mN$ to $mM$ parameters through
the target-specific parameterisation. Under the stated assumptions,
the target errors converge to a tunable neighbourhood of zero, and
sampled barrier Lyapunov function feedback maintains the envelope
throughout each trial, including between samples.

At comparable tracking accuracy, the proposed method required 71\%
fewer trials than the dither-based full-grid ILC baseline to reach
and stay within tolerance in simulation. On the ArmMotus M2, six
learned corrections kept all three target errors below 7~mm from
trial~114 onward, and the measured tracking error stayed within
the 20~mm envelope in the reported trials.

Future work will address non-repetitive disturbances, incorporate
input saturation while preserving the tracking-error envelope, and
explore Newton-type optimisation methods to reduce the number of
learning trials.

\appendix[Proofs]

Owing to space limitations, we present proof sketches. The detailed
proofs in~\cite{Li2024Thesis} treat the case with input constraints.
The same proof arguments apply here with minor modifications.

\subsection{Proof of Theorem~\ref{thm:envelope}}
Let $\iota_i(t)=\iota(\bfe^c_i(t))$ and $V_i(t)=V_b(\iota_i(t))$. Along the solutions of~\eqref{eq:plant} with $\bfu^c_i=\bfu^{fb}_i+\bfu^{ff}_i$,
\begin{equation*}
\dot V_i=\frac{2}{\Delta^2}V_b'(\iota_i)\,\bfe^{c\top}_i\Big(\dot{\bfy}_r-\frac{\partial\bfh}{\partial\bfx}\big(\bff+\bfg\bfu^{fb}_i+\bfg\bfu^{ff}_i\big)\Big).
\end{equation*}

Substituting~\eqref{eq:fb} and using Assumption~\ref{ass:rd1} gives
\begin{equation*}
\dot V_i\le\frac{2}{\Delta^2}V_b'(\iota_i)\,|\bfe^c_i|\Big(B_1-\frac{2C_0}{\Delta^2}V_b'(\iota_i)\,|\bfe^c_i|\Big),
\end{equation*}
where $C_0>0$ is the constant in Assumption~\ref{ass:rd1} and $B_1$ bounds
$|\dot{\bfy}_r-(\partial\bfh/\partial\bfx)(\bff+\bfg\bfu^{ff}_i)|$.
Such a $B_1$ exists and is independent of $i$ and $t$: while $|\bfe^c_i(t)|<\Delta$,
the output satisfies $|\bfy_i(t)|\le\bar y_r+\Delta$ with $\bar y_r=\max_{t\in[0,T_f]}|\bfy_r(t)|$,
so by Assumption~\ref{ass:bobs} the state remains in the compact set
$\mathcal{D}_\Delta=\{\bfx:|\bfx|\le\alpha_y(\bar y_r+\Delta)+c_y\}$.
By Assumption~\ref{ass:lipschitz}, $\bff$, $\bfg$ and $\partial\bfh/\partial\bfx$ are continuous
and hence bounded on $\mathcal{D}_\Delta$; $\dot{\bfy}_r$ is bounded on $[0,T_f]$ by
Assumption~\ref{ass:reference}; and the feedforward input is bounded uniformly across trials.
Since $V_b'(\iota)\to\infty$ as $\iota\to1$, there exists $\bar\iota\in(0,1)$ such that
$\frac{2C_0}{\Delta}V_b'(\iota)\sqrt{\iota}>B_1$ for all $\iota\in[\bar\iota,1)$.
With $|\bfe^c_i|=\Delta\sqrt{\iota_i}$, this gives $\dot V_i<0$ whenever $\iota_i\in[\bar\iota,1)$.
Since $\bfe^c_i(0)=\mathbf{0}$ by Assumption~\ref{ass:reset} and $V_b$ is increasing,
$\iota_i(t)$ cannot exceed $\bar\iota$. Hence
$|\bfe^c_i(t)|\le\Delta\sqrt{\bar\iota}=\Delta-c$ with $c=\Delta(1-\sqrt{\bar\iota})>0$,
independent of $i$. \hfill$\blacksquare$

\subsection{Proof of Proposition~\ref{prop:closeness_0}}
By Theorem~\ref{thm:envelope} and Assumption~\ref{ass:bobs}, the states $\bfx^c_i$ of the loop without sampling lie in a compact set $\mathcal{D}_1$ that does not depend on $i$. Let $\mathcal{D}_2\supset\mathcal{D}_1$ be a larger compact set, and let $T_e$ be the first time at which the state $\bfx_i$ of the sampled-data loop leaves $\mathcal{D}_2$. On $\mathcal{D}_2$ and for bounded corrections, the total input can be written as $W(\bfx,\bfu^{ff})$ and the vector field as $F(\bfx,W(\bfx,\bfu^{ff}))$, both Lipschitz with constants $L_W$ and $L_F$. Both loops start from $\bfx_r(0)$ and use the same piecewise-constant feedforward; they differ only in that the sampled feedback is evaluated at $\bfx_i(s\delta t)$ for $t\in[s\delta t,(s+1)\delta t)$. Since $|\bfx_i(\tau)-\bfx_i(s\delta t)|\le B_F\delta t$ on each interval, where $B_F$ bounds $|F|$ on $\mathcal{D}_2$,
\begin{equation*}
|\bfx^c_i(t)-\bfx_i(t)|\le\int_0^t L_F(1+L_W)|\bfx^c_i(\tau)-\bfx_i(\tau)|\,\mathrm{d}\tau+c_1\delta t
\end{equation*}
for $t\le\min\{T_e,T_f\}$, with $c_1$ independent of $i$. Gronwall's inequality~\cite{Khalil2002} gives $|\bfx^c_i(t)-\bfx_i(t)|\le c_1\delta t\,e^{L_F(1+L_W)T_f}$. For $\delta t$ small enough, this bound keeps $\bfx_i$ inside $\mathcal{D}_2$, which contradicts the definition of $T_e$ unless $T_e\ge T_f$. The claim follows from $|\bfe^c_i-\bfe_i|\le L_h|\bfx^c_i-\bfx_i|$. \hfill$\blacksquare$

\subsection{Proof of Theorem~\ref{thm:exact}}
The proof uses a composite energy function (CEF). It first shows that the CEF does not increase from one trial to the next and then uses its convergence to show that the target errors vanish. Throughout, $n_h=1$, so the correction for target $l$ acts at $k^l-1$, and $(\bfy^d_r,\bfx^d_r,\bfu^d_r)$ is the reference triple of Proposition~\ref{prop:ref}.

\textit{Notation and bounds:} Define $\delta\bfx_i[k]=\bfx^d_r[k]-\bfx_i[k]$ and $\delta\bar{\bfu}_{i,l}=\bar{\bfu}_{r,l}-\bar{\bfu}_{i,l}$. Every trial, and also the reference triple, is a trajectory of the sampled-data loop with corrections that remain in a bounded neighbourhood of $\bar{\bfu}_r$. By Proposition~\ref{prop:envelope} and Assumption~\ref{ass:bobs}, their states lie in a compact set $\mathcal{D}$. Let $L_f^d$ and $L_g^d$ be Lipschitz constants of $\bff_d$ and $\bfg_d$ on $\mathcal{D}$, $L_h$ that of $\bfh$, and $L_{fb}$ that of the feedback law~\eqref{eq:fb} on the corresponding set of errors, and let $B_g$, $B_u$ and $B_S$ bound $|\bfg_d|$, $|\bfu^d_r[k]|$ and the sensitivities $|\partial\bfy_i[k^j]/\partial\bar{\bfu}_l|$, respectively.

\textit{Composite energy function:} For $\lambda\in(0,1)$ and $\mu>0$, let
\begin{equation*}
E_i=\lambda^{k^{M-1}}|\delta\bfx_{i-1}[k^{M-1}]|^2+\mu\sum_{l=0}^{M-1}\lambda^{k^l}|\delta\bar{\bfu}_{i,l}|^2,
\end{equation*}
with $\delta\bfx_{-1}=\mathbf{0}$. The difference $E_{i+1}-E_i$ contains the nonpositive term $-\lambda^{k^{M-1}}|\delta\bfx_{i-1}[k^{M-1}]|^2$. Dropping it gives
\begin{equation}\label{eq:cef_increment}
E_{i+1}-E_i\le\eta_x+\eta_v,
\end{equation}
where
\begin{equation*}
\begin{aligned}
\eta_x&=\lambda^{k^{M-1}}|\delta\bfx_i[k^{M-1}]|^2,\\
\eta_v&=\mu\sum_{l=0}^{M-1}\lambda^{k^l}\big(|\delta\bar{\bfu}_{i+1,l}|^2-|\delta\bar{\bfu}_{i,l}|^2\big).
\end{aligned}
\end{equation*}

\textit{Step 1 (bound on $\eta_x$):} Since $\delta\bfx_i[0]=\mathbf{0}$ by Assumption~\ref{ass:reset}, a telescoping sum gives
\begin{equation*}
\eta_x=\sum_{s=0}^{k^{M-1}-1}\lambda^{s+1}\Big(|\delta\bfx_i[s+1]|^2-\frac{1}{\lambda}|\delta\bfx_i[s]|^2\Big).
\end{equation*}
By~\eqref{eq:plant_d},
\begin{equation*}
|\delta\bfx_i[s+1]|\le(L_f^d+L_g^dB_u)|\delta\bfx_i[s]|+B_g|\bfu^d_r[s]-\bfu_i[s]|.
\end{equation*}
If no correction acts at $s$, the two inputs differ only through the feedback, and $|\bfu^d_r[s]-\bfu_i[s]|\le L_{fb}L_h|\delta\bfx_i[s]|$. Hence
\begin{equation*}
|\delta\bfx_i[s+1]|\le c_1|\delta\bfx_i[s]|,\qquad c_1=L_f^d+L_g^dB_u+B_gL_{fb}L_h .
\end{equation*}
At $s=k^l-1$, the correction adds the term $B_g|\delta\bar{\bfu}_{i,l}|$. Squaring and applying Young's inequality with a constant $c_2>0$ gives
\begin{equation*}
|\delta\bfx_i[k^l]|^2\le c_3|\delta\bfx_i[k^l-1]|^2+c_4|\delta\bar{\bfu}_{i,l}|^2,
\end{equation*}
with $c_3=c_1(c_1+B_gc_2)$ and $c_4=B_g(B_g+c_1/c_2)$. Since $c_3\ge c_1^2$, substitution into $\eta_x$ yields
\begin{equation}\label{eq:eta_x}
\begin{aligned}
\eta_x\le{}&-\Big(\frac{1}{\lambda}-c_3\Big)\sum_{s=0}^{k^{M-1}-1}\lambda^{s+1}|\delta\bfx_i[s]|^2\\
&+c_4\sum_{l=0}^{M-1}\lambda^{k^l}|\delta\bar{\bfu}_{i,l}|^2 .
\end{aligned}
\end{equation}

\textit{Step 2 (bound on $\eta_v$).}
Using~\eqref{eq:gd_p2p} and~\eqref{eq:gradient}, we obtain
\begin{equation*}
\delta\bar{\bfu}_{i+1,l}
=
\delta\bar{\bfu}_{i,l}
-\varepsilon\kappa
\sum_{j=l}^{M-1}
\left(\frac{\partial\bfy_i[k^j]}{\partial\bar{\bfu}_l}\right)^{\!\top}
\bfe_i[k^j],
\end{equation*}
where the derivatives are evaluated along trial $i$. The sum starts
at $j=l$ because the correction for target $l$ can affect that target
and subsequent targets. Since $\bfy_r^d[k^j]=\bfy_r(k^j\delta t)$,
the target error satisfies
$\bfe_i[k^j]=\bfh(\bfx_r^d[k^j])-\bfh(\bfx_i[k^j])$.
Applying the integral form of the mean-value theorem and substituting
the sampled-data dynamics~\eqref{eq:plant_d} gives
\begin{equation*}
\begin{aligned}
\bfe_i[k^j]={}&\bar H_{i,j}\Big[
\bff_d(\bfx_r^d[k^j-1])-\bff_d(\bfx_i[k^j-1])\\
&+\big(\bfg_d(\bfx_r^d[k^j-1])-\bfg_d(\bfx_i[k^j-1])\big)
  \bfu_r^d[k^j-1]\\
&+\bfg_d(\bfx_i[k^j-1])
  \big(\bfu_r^{fb,d}[k^j-1]-\bfu_i^{fb}[k^j-1]\big)\\
&+\bfg_d(\bfx_i[k^j-1])\,\delta\bar{\bfu}_{i,j}\Big],
\end{aligned}
\end{equation*}
where
\[
\bar H_{i,j}
=
\int_0^1
\frac{\partial\bfh}{\partial\bfx}
\big(\bfx_i[k^j]+\tau\,\delta\bfx_i[k^j]\big)\,\mathrm{d}\tau
\]
and $\bfu_r^{fb,d}$ is the feedback component of $\bfu_r^d$.
The last term isolates the direct effect of the correction error
$\delta\bar{\bfu}_{i,j}$ on the error at target $j$. For $j=l$, the last term contributes $-\varepsilon\kappa P_{i,l}\,\delta\bar{\bfu}_{i,l}$ to $\delta\bar{\bfu}_{i+1,l}$, with
\begin{equation*}
P_{i,l}=\Big(\frac{\partial\bfy_i[k^l]}{\partial\bar{\bfu}_l}\Big)^{\!\top}\bar H_{i,l}\,\bfg_d(\bfx_i[k^l-1]),
\end{equation*}
where $\partial\bfy_i[k^l]/\partial\bar{\bfu}_l=(\partial\bfh/\partial\bfx)(\bfx_i[k^l])\,\bfg_d(\bfx_i[k^l-1])$ for $n_h=1$. Bounding the remaining terms with the constants above gives
\begin{equation}\label{eq:dv_bound}
|\delta\bar{\bfu}_{i+1,l}|\le|I-\varepsilon\kappa P_{i,l}|\,|\delta\bar{\bfu}_{i,l}|+\varepsilon\big(c_5|\delta\bfx_i[k^l-1]|+\zeta_{i,l}\big),
\end{equation}
where $c_5=\kappa B_SL_hc_1$, $c_6=\kappa B_SL_hB_g$, and
\begin{equation*}
\zeta_{i,l}=\sum_{j=l+1}^{M-1}\big(c_5|\delta\bfx_i[k^j-1]|+c_6|\delta\bar{\bfu}_{i,j}|\big)
\end{equation*}
collects the coupling with the later targets. Under Assumption~\ref{ass:rd1}, there exist $\rho_1\in(0,1)$ and $\varepsilon'>0$ such that $|I-\varepsilon\kappa P_{i,l}|\le\rho_1$ for $\varepsilon\in(0,\varepsilon']$. Let $\rho_2=1-\rho_1^2$.

Squaring~\eqref{eq:dv_bound}, subtracting $|\delta\bar{\bfu}_{i,l}|^2$ and bounding the cross terms by completing squares with positive constants $c_7$, $c_8$ and $c_9$ gives
\begin{equation*}
\begin{aligned}
|\delta\bar{\bfu}_{i+1,l}|^2-|\delta\bar{\bfu}_{i,l}|^2\le{}&-(\rho_2-\varepsilon^2a_1)|\delta\bar{\bfu}_{i,l}|^2\\
&+\varepsilon^2a_2|\delta\bfx_i[k^l-1]|^2+\varepsilon^2a_3\zeta_{i,l}^2,
\end{aligned}
\end{equation*}
with $a_1=c_5c_6/c_7+c_6/c_9$, $a_2=c_5^2+c_5c_6c_7+c_5c_8$ and $a_3=1+c_5/c_8+c_6c_9$. Multiplying by $\mu\lambda^{k^l}$ and summing over $l$,
\begin{equation}\label{eq:eta_v}
\begin{aligned}
\eta_v\le{}&-\mu(\rho_2-\varepsilon^2a_1)\sum_{l=0}^{M-1}\lambda^{k^l}|\delta\bar{\bfu}_{i,l}|^2\\
&+\mu\varepsilon^2a_2\sum_{l=0}^{M-1}\lambda^{k^l}|\delta\bfx_i[k^l-1]|^2+\mu\varepsilon^2a_3\sum_{l=0}^{M-1}\lambda^{k^l}\zeta_{i,l}^2.
\end{aligned}
\end{equation}

\textit{Step 3 (nonincreasing CEF):} In~\eqref{eq:eta_v}, the term $|\delta\bfx_i[k^l-1]|^2$ has the weight $\lambda^{k^l}$, as in the first sum of~\eqref{eq:eta_x}. Substituting~\eqref{eq:eta_x} and~\eqref{eq:eta_v} into~\eqref{eq:cef_increment} therefore gives
\begin{equation*}
\begin{aligned}
E_{i+1}-E_i\le{}&-\Big(\frac{1}{\lambda}-\Omega_1\Big)\sum_{s=0}^{k^{M-1}-1}\lambda^{s+1}|\delta\bfx_i[s]|^2\\
&-\mu(\rho_2-\Omega_2)\sum_{l=0}^{M-1}\lambda^{k^l}|\delta\bar{\bfu}_{i,l}|^2\\
&+\mu\Omega_3\sum_{l=0}^{M-1}\lambda^{k^l}\zeta_{i,l}^2,
\end{aligned}
\end{equation*}
where $\Omega_1=c_3+\mu\varepsilon^2a_2$, $\Omega_2=c_4/\mu+\varepsilon^2a_1$ and $\Omega_3=\varepsilon^2a_3$. Let $\mu=\varepsilon^{-2}$. For the selected $c_7$, $c_8$ and $c_9$, $\lambda$ can be chosen sufficiently small that $1/\lambda>\Omega_1$. Since $P_{i,l}$ is positive definite, $1-|I-\varepsilon\kappa P_{i,l}|^2>\varepsilon^2c$ for any $c>0$ and sufficiently small $\varepsilon$, so there exists $\varepsilon''>0$ with $\rho_2>\Omega_2$ for $\varepsilon\in(0,\varepsilon'']$. The last sum contains only quantities of the later targets $j>l$, which appear in the first two sums with the weights $\lambda^{k^j}$; for the selected $\lambda$, there exists $\varepsilon'''>0$ such that these terms are dominated by the first two sums for $\varepsilon\in(0,\varepsilon''']$. With $\varepsilon_2^*=\min\{\varepsilon',\varepsilon'',\varepsilon'''\}$, this yields constants $c_{10},c_{11}>0$ such that
\begin{equation*}
\begin{aligned}
E_{i+1}-E_i\le{}&-c_{10}\sum_{s=0}^{k^{M-1}-1}\lambda^{s+1}|\delta\bfx_i[s]|^2\\
&-c_{11}\sum_{l=0}^{M-1}\lambda^{k^l}|\delta\bar{\bfu}_{i,l}|^2\le0
\end{aligned}
\end{equation*}
for all $i\in\mathbb{N}$ and $\varepsilon\in(0,\varepsilon_2^*]$.

\textit{Step 4 (convergence):} The sequence $E_i$ is nonnegative and nonincreasing, and $E_0=\mu\sum_{l}\lambda^{k^l}|\bar{\bfu}_{r,l}-\bar{\bfu}_{0,l}|^2$ is finite for any bounded initial correction. Summing the last inequality over $i$ gives
\begin{equation*}
\sum_{i=0}^{\infty}\Big(c_{10}\sum_{s=0}^{k^{M-1}-1}\lambda^{s+1}|\delta\bfx_i[s]|^2+c_{11}\sum_{l=0}^{M-1}\lambda^{k^l}|\delta\bar{\bfu}_{i,l}|^2\Big)\le E_0 .
\end{equation*}
Hence, as $i\to\infty$, $\delta\bfx_i[s]\to\mathbf{0}$ for $0\le s\le k^{M-1}-1$ and $\delta\bar{\bfu}_{i,l}\to\mathbf{0}$ for all $l$. Step~1 then gives $\delta\bfx_i[k^{M-1}]\to\mathbf{0}$, and $|\bfe_i[k^l]|\le L_h|\delta\bfx_i[k^l]|$ gives $\lim_{i\to\infty}\bfe_i[k^l]=\mathbf{0}$ for $l=0,1,\ldots,M-1$. \hfill$\blacksquare$

\subsection{Proof of Theorem~\ref{thm:dd}}
The update~\eqref{eq:dd_p2p} is the update~\eqref{eq:dither} applied to $J(\bar{\bfu})$, and~\eqref{eq:gd_p2p} is the gradient iteration~\eqref{eq:gd}. Let $L$ be a Lipschitz constant of $\bar{\Phi}$ on the closed ball $\bar B_r(\bar{\bfu}_r)$. The proof follows the trajectory-based argument of~\cite{LailaEtAl2006}: the gradient iteration converges uniformly in $\varepsilon$, and Lemma~\ref{lem:closeness} carries this property over to the dither-based update on windows of fixed length in the slow time $\varepsilon i$.

\textit{Step 1 (gradient iteration):} Under the local strong convexity and $\varepsilon\le1/\ell$, the gradient iteration satisfies $|\bar{\bfu}_{i+1}-\bar{\bfu}_r|\le|\bar{\bfu}_i-\bar{\bfu}_r|$ and $J(\bar{\bfu}_i)\le|\bar{\bfu}_0-\bar{\bfu}_r|^2/(2\varepsilon i)$ for $i\ge1$~\cite{Bubeck2015}, where $J(\bar{\bfu}_r)=0$. Since $J$ is continuous and $\bar{\bfu}_r$ is its unique minimiser, these two bounds give a class-$\mathcal{KL}$ function $\beta_u$, independent of $\varepsilon\in(0,1/\ell]$, such that
\begin{equation}\label{eq:gd_kl}
|\bar{\bfu}_i-\bar{\bfu}_r|\le\beta_u(|\bar{\bfu}_0-\bar{\bfu}_r|,\varepsilon i),\qquad i\in\mathbb{N},
\end{equation}
that is, the gradient iteration is locally asymptotically stable on $B_r(\bar{\bfu}_r)$, uniformly in $\varepsilon$~\cite{LiEtAl2022}.

\textit{Step 2 (initial set):} Let $\Delta_u>0$ be such that $|\bfe_0[k^l]|\le\Delta_e$ for $l=0,1,\ldots,M-1$ whenever $|\bar{\bfu}_0-\bar{\bfu}_r|\le\Delta_u$.

\textit{Step 3 (first window):} Let $\nu_u=\nu/L$. Choose $c_\nu\in(0,\Delta_u]$ with $\beta_u(c_\nu,0)\le\nu_u/2$, and a positive integer $K_2$ such that $\beta_u(\Delta_u,s)\le\min\{\nu_u,c_\nu\}/2$ for all $s\ge K_2/2$. Let $N_w=\lfloor K_2/(\varepsilon K)\rfloor K$, so that $\varepsilon N_w\ge K_2/2$ for $\varepsilon\le K_2/(2K)$. By Lemma~\ref{lem:closeness} with $H=K_2$, there is $\varepsilon^*\in(0,\min\{1/\ell,K_2/(2K)\}]$ such that, for every $\varepsilon\in(0,\varepsilon^*]$, the solutions of~\eqref{eq:dither} and~\eqref{eq:gd} from the same initial correction with $|\bar{\bfu}_0-\bar{\bfu}_r|\le\Delta_u$ satisfy $|\bar{\bfu}^a_i-\bar{\bfu}_i|\le\min\{\nu_u,c_\nu\}/2$ for $0\le i\le N_w$. Together with~\eqref{eq:gd_kl},
\begin{equation*}
|\bar{\bfu}^a_i-\bar{\bfu}_r|\le\beta_u(|\bar{\bfu}_0-\bar{\bfu}_r|,\varepsilon i)+\frac{\nu_u}{2},\qquad 0\le i\le N_w,
\end{equation*}
and $|\bar{\bfu}^a_{N_w}-\bar{\bfu}_r|\le\min\{\nu_u,c_\nu\}$.

\textit{Step 4 (subsequent windows):} Reinitialise the gradient iteration at $\bar{\bfu}^a_{N_w}$. Since $|\bar{\bfu}^a_{N_w}-\bar{\bfu}_r|\le c_\nu\le\Delta_u$, \eqref{eq:gd_kl} gives $|\bar{\bfu}_i-\bar{\bfu}_r|\le\beta_u(c_\nu,0)\le\nu_u/2$ for $N_w\le i\le2N_w$ and $|\bar{\bfu}_{2N_w}-\bar{\bfu}_r|\le\min\{\nu_u,c_\nu\}/2$. Since $N_w$ is a multiple of the dither period $K$, Lemma~\ref{lem:closeness} applies on this window with the same $\varepsilon^*$. Hence $|\bar{\bfu}^a_i-\bar{\bfu}_r|\le\nu_u$ for $N_w\le i\le2N_w$ and $|\bar{\bfu}^a_{2N_w}-\bar{\bfu}_r|\le c_\nu$. By induction, $|\bar{\bfu}^a_i-\bar{\bfu}_r|\le\nu_u$ for all $i\ge N_w$.

\textit{Step 5 (target errors):} Steps 3 and 4 imply semi-global practical convergence of the corrections: there is a class-$\mathcal{KL}$ function $\beta_1$ such that $|\bar{\bfu}^a_i-\bar{\bfu}_r|\le\max\{\beta_1(|\bar{\bfu}_0-\bar{\bfu}_r|,\varepsilon i),\nu_u\}$ for all $i\in\mathbb{N}$. Since $\bar{\Phi}(\bar{\bfu}_r)=\mathbf{0}$, $|\bfe_i[k^l]|\le|\bar{\bfe}_i|\le L|\bar{\bfu}^a_i-\bar{\bfu}_r|$. Substituting this bound, with $\nu_u=\nu/L$, yields~\eqref{eq:spa}. Since $\bar{\bfu}^a_i$ remains in $B_r(\bar{\bfu}_r)$, the feedforward inputs are uniformly bounded, and Proposition~\ref{prop:envelope} gives $|\bfe_i(t)|<\Delta$ in every trial. \hfill$\blacksquare$

\bibliographystyle{IEEEtran}
\bibliography{TCST_References}

\end{document}